\documentclass[11pt,a4paper]{article}
\usepackage[T1]{fontenc}
\usepackage[utf8]{inputenc}
\usepackage{lmodern}
\usepackage[margin=2.5cm]{geometry}
\usepackage{amsmath,amssymb,amsthm}
\usepackage{graphicx}
\usepackage{booktabs}
\usepackage{array}
\usepackage{xcolor}
\usepackage{tikz}
\usetikzlibrary{decorations.pathmorphing,calc,arrows.meta}
\usepackage[colorlinks=true,linkcolor=blue!50!black,citecolor=green!40!black,urlcolor=blue!50!black]{hyperref}
\usepackage[font=small,labelfont=bf]{caption}
\usepackage{orcidlink}
\usepackage[section]{placeins}

\numberwithin{equation}{section}

\newtheorem{conjecture}{Conjecture}
\theoremstyle{remark}

\newcommand{\Phib}{\Phi_\bullet}
\newcommand{\Phibb}{\Phi_{\bullet\bullet}}
\newcommand{\Psid}{\Psi_\diamond}
\newcommand{\Phid}{\Phi_\diamond}
\newcommand{\Db}{\Delta_\bullet}
\newcommand{\hd}{h_\diamond}
\newcommand{\dF}{d_{\mathrm F}}
\newcommand{\Tnn}{T_{nn}}
\newcommand{\B}{\mathbb{B}}
\newcommand{\Hh}{\mathbb{H}}
\newcommand{\R}{\mathbb{R}}
\newcommand{\Z}{\mathbb{Z}}
\newcommand{\PP}{\mathbb{P}}
\newcommand{\EE}{\mathbb{E}}
\newcommand{\la}{\langle}
\newcommand{\ra}{\rangle}
\newcommand{\one}{\mathbf{1}}
\newcommand{\hcap}{\mathrm{hcap}}
\newcommand{\dd}{\mathrm{d}}
\newcommand{\conn}{\mathrm{c}}

\title{Three-dimensional self-avoiding walks,\\ restriction and conformal field theory}
\author{Denis Bernard\,\orcidlink{0000-0002-5492-8360}\thanks{\texttt{denis.bernard@phys.ens.fr}}\\[2mm]
{\small Laboratoire de Physique de l'\'Ecole Normale Sup\'erieure, CNRS, ENS \& PSL University,}\\
{\small Sorbonne Universit\'e, Universit\'e Paris Cit\'e, 75005 Paris, France.}}
\date{\small \today}

\begin{document}
\maketitle

\begin{abstract}
The restriction property of self-avoiding walks (SAW) --- conditioning a walk to avoid a subset of
its domain is equivalent to removing that subset --- holds in any dimension. We translate it into
field theory and show how it constrains operator product expansions (OPE): conditioning the walk to
visit infinitesimal boundary regions is implemented by the stress tensor, which therefore appears as
the leading non-trivial field in boundary OPEs. In three dimensions this leads us to conjecture that
the probability that a chordal SAW in the unit ball, from the north pole to a boundary point at polar
angle $\theta$, visits a small ball at the centre behaves as $|\sin(\theta/2)|^3$. Monte Carlo
simulations on the cubic lattice give the angular exponent $3.00\pm0.01$ and show good agreement with
the conjectured $\theta$-dependence. Moving the small ball away from the centre provides a test of
conformal invariance, and the simulations support the conformally covariant extension of the
prediction.
\end{abstract}

\tableofcontents

%%%% ---- sec1_intro.tex ----
%======================================================================
\section{Introduction}
\label{sec:intro}
%======================================================================

Self-avoiding walks (SAW) are the simplest lattice model of a long flexible polymer in a good
solvent: nearest-neighbour paths on a lattice that never visit a site twice, weighted by a fugacity
per step \cite{Flory,MadrasSlade}. Their large-scale behaviour is universal and is described by the
$n\to0$ limit of the $O(n)$ field theory \cite{deGennes72}. In two dimensions the critical exponents
are known exactly \cite{Nienhuis82,DuminilSmirnov}, and the scaling limit of the walk is conjectured
to be the Schramm--Loewner evolution $\mathrm{SLE}_{8/3}$ \cite{LSW-SAW}, a conjecture supported by
extensive simulations \cite{Kennedy02,Kennedy04}. Above four dimensions the walk is Brownian. Indeed,
the trace of a simple random walk has fractal dimension $2$, and two independent random walks intersect
only finitely many times when $d>4$ \cite{ErdosTaylor60,Lawler-intersections}. Self-avoidance is then
irrelevant at large scales, and the scaling limit of the SAW is Brownian motion, as proved for $d\geq5$
\cite{HaraSlade}. In $d=4$ the expected number of intersections of two independent walks of $N$ steps grows
like $\log N$, and the mean-field behaviour acquires logarithmic corrections, as proved for the
susceptibility of the weakly self-avoiding walk \cite{BauerschmidtBrydgesSlade15}. In three dimensions no exact result is available. The Flory exponent, which
governs the size $\la|\gamma_N|^2\ra\sim N^{2\nu}$ of an $N$-step walk $(\gamma_0=0,\gamma_1,\dots,\gamma_N)$, is known numerically with
high precision, $\nu=0.58759700(40)$ \cite{ClisbyDunweg}, so that the fractal dimension of the walk
is $\dF=1/\nu=1.701847(1)$. Its scaling limit is expected to be conformally invariant
\cite{Cardy84,Kennedy13,Kennedy14}, and conformal bootstrap methods have been applied to the $O(n)$
model continued to $n\to0$ \cite{ShimadaHikami}.

A structural property of SAW plays a central role: the \emph{restriction property} \cite{LSW-restriction,Werner-survey}. It relates a probabilistic operation, conditioning, to
a geometric one, deforming the domain: for walks between two marked points of a domain
$D$, conditioning the walk not to visit a subset $A\subset D$ gives the same law as the walk in
the smaller domain $D\setminus A$. In two dimensions, Lawler, Schramm and Werner showed that restriction together with
conformal invariance characterises $\mathrm{SLE}_{8/3}$ among measures on simple curves
\cite{LSW-restriction}. In conformal field theory (CFT) language, restriction is tied to the
vanishing of the central charge, $c=0$, and to the identification of the stress tensor with the
field that conditions the curve to visit an infinitesimal neighbourhood of a boundary point
\cite{FriedrichWerner02,FriedrichWerner03,BauerBernard03,FriedrichKalkkinen,DoyonRivaCardy,Doyon13}.

The restriction property is not specific to two dimensions. On the lattice it is an immediate
consequence of the definition of the SAW measure (Section~\ref{sec:restriction}) and it holds in
any dimension, at the critical fugacity or not. The question we address is whether it can be used
in dimension three to obtain quantitative information on the walk. Conformal invariance in
$d\geq3$ involves only a finite-dimensional group, and it does not by itself determine much. We
therefore try to combine three ingredients: the restriction property, global conformal invariance,
and the structure of the operator product expansion (OPE). The first step, which we develop in
Section~\ref{sec:restriction}, is an algebraic framework that translates restriction into field
theory. It is valid in any dimension and does not use any specifically two-dimensional tool. Its
main elements are the following.
\begin{itemize}
\item Each subset $A\subset D$ defines a non-local \emph{conditioning field} $\Phi_A=\one_{\gamma\cap
A\neq\emptyset}$. The restriction property becomes the non-linear identity \eqref{eq:fundamental}
between correlation functions in $D$ and in $D\setminus A$, and the fields $\Phi_A$ form an algebra
\eqref{eq:union}.
\item Small balls define a local \emph{pinching field} $\Phib$, of dimension $\Db=d-\dF$, which
conditions the walk to visit (a neighbourhood of) a point.
\item When $A$ is an infinitesimal subset attached to the boundary, removing $A$ is a deformation of
the domain, and such deformations are generated by the stress tensor. The conditioning field of a
small boundary set is therefore the normal--normal component $\Tnn$ of the stress tensor,
eq.~\eqref{eq:boundary-restriction}.
\end{itemize}
In Section~\ref{sec:ope} we draw consequences for the operator algebra. The two basic ones are
boundary OPEs in which the stress tensor is the leading non-trivial boundary field:
\begin{equation}
\begin{alignedat}{2}
\Phib(x)\;&\simeq\; C_{\bullet T}\, y^{\dF}\,\Tnn(x_0)+\cdots, &\qquad& y\to0,\\
\Psid(a)\,\Psid(b)\;&\simeq\; |a-b|^{-2\hd}\Big(1+C_{\diamond\diamond T}\,|a-b|^{d}\,\Tnn(a)+\cdots\Big), &\qquad& b\to a,
\end{alignedat}
\label{eq:intro-ope}
\end{equation}
where $y$ is the distance from the bulk point $x$ to the boundary, $x_0$ the closest boundary point, and $\Psid$ is the
boundary field, of dimension $\hd$, that creates the walk at its end points. The identity does not
appear in the first OPE, and the leading non-trivial field of the second one, which is geometrically the
boundary two-leg field, has dimension $d$. This is the scaling dimension of the stress tensor, which is protected: since $T_{\mu\nu}$ is conserved, its
dimension is exactly $d$, without anomalous part, and so is that of its boundary component $\Tnn$, the displacement
operator of boundary CFT \cite{McAvityOsborn,Billo16}. These two OPEs have a geometric interpretation:
a walk forced to approach the boundary, or a short excursion between two nearby boundary points, acts
on the rest of the system as a small deformation of the domain.

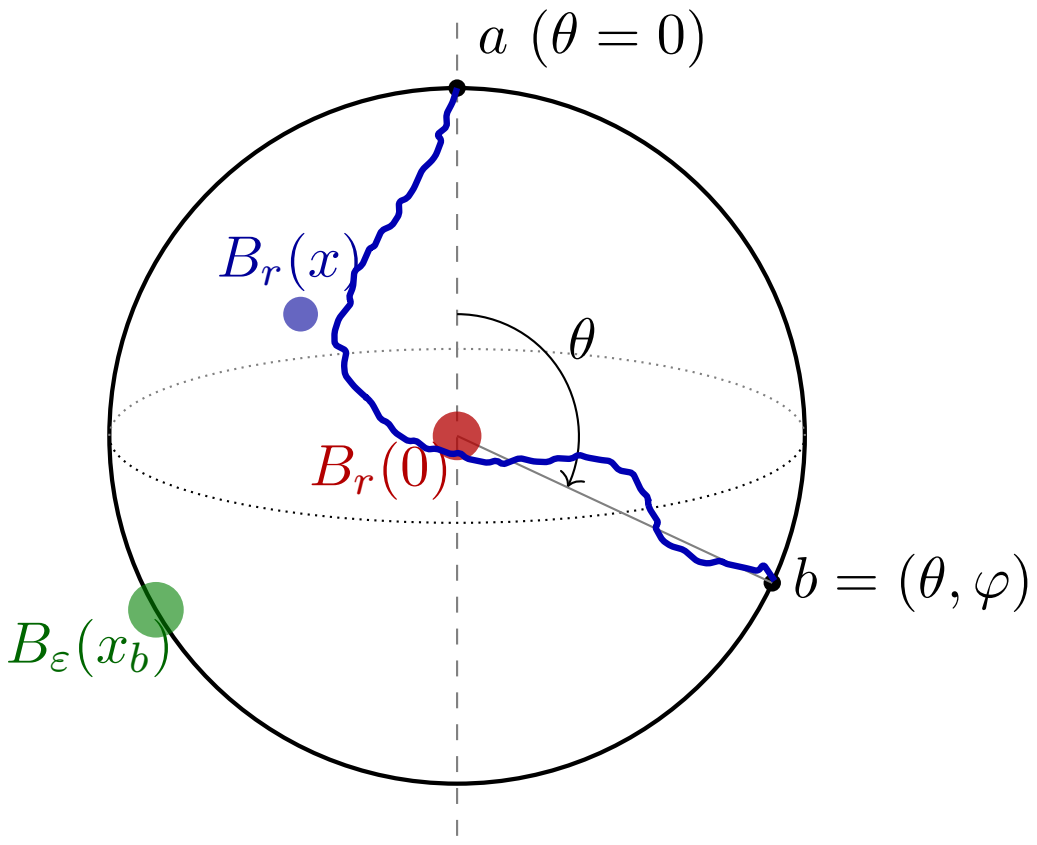
\begin{figure}[t]
\centering
\begin{tikzpicture}[scale=2.3]
  % ball
  \draw[thick] (0,0) circle (1);
  \draw[densely dotted] (-1,0) arc (180:360:1 and 0.25);
  \draw[densely dotted,gray] (-1,0) arc (180:0:1 and 0.25);
  % axis
  \draw[dashed,gray] (0,-1.15) -- (0,1.2);
  % points
  \coordinate (a) at (0,1);
  \coordinate (b) at ({sin(115)},{cos(115)});
  \fill (a) circle (0.025) node[above right] {$a$ ($\theta=0$)};
  \fill (b) circle (0.025) node[right] {$b=(\theta,\varphi)$};
  % angle
  \draw[->] (0,0.35) arc (90:-25:0.35);
  \node at (0.36,0.28) {$\theta$};
  \draw[gray] (0,0) -- (b);
  % small ball at origin
  \fill[red!70!black,opacity=0.75] (0,0) circle (0.07);
  \node[red!70!black] at (-0.22,-0.1) {$B_r(0)$};
  % probe ball off centre
  \fill[blue!60!black,opacity=0.6] (-0.45,0.35) circle (0.05);
  \node[blue!60!black] at (-0.48,0.5) {$B_r(x)$};
  % boundary neighbourhood
  \coordinate (xb) at ({sin(-120)},{cos(-120)});
  \fill[green!50!black,opacity=0.6] (xb) circle (0.08);
  \node[green!40!black] at ({1.22*sin(-120)},{1.22*cos(-120)}) {$B_\varepsilon(x_b)$};
  % a SAW-like curve
  \draw[very thick,blue!70!black,decoration={random steps,segment length=2.2pt,amplitude=1.1pt},decorate,rounded corners=0.6pt]
     (a) .. controls (-0.1,0.6) and (-0.5,0.4) .. (-0.25,0.1) .. controls (0.05,-0.25) and (0.45,0.1) .. (0.55,-0.2) .. controls (0.65,-0.45) and (0.85,-0.3) .. (b);
\end{tikzpicture}
\caption{Geometry of the conjecture: chordal SAW $\gamma$ in the unit ball $\B$ from the
north pole $a$ to a boundary point $b$ at polar angle $\theta$ and azimuth $\varphi$. The events
considered are visits of a small ball $B_r(0)$ at the centre (Section~\ref{sec:conjecture}), of a
small ball $B_r(x)$ off the centre (Section~\ref{sec:covariance}), and of a small neighbourhood
$B_\varepsilon(x_b)$ of a boundary point (Section~\ref{sec:bdry-conj}).}
\label{fig:geometry}
\end{figure}

The second OPE constrains the probability that a walk between two nearby boundary points visits a
given region. It leads us to the conjecture that motivates this work. Let $\B\subset\R^d$ be the
unit ball, $a$ its north pole and $b$ a boundary point at polar angle $\theta$, and let
$\gamma$ be the chordal SAW from $a$ to $b$ in $\B$, with law $\PP_{a,b;\B}$ (Fig.~\ref{fig:geometry}). We
conjecture (Section~\ref{sec:conjecture}) that, for a small ball $B_r(0)$ centred at the origin,
\begin{equation}
\PP_{a,b;\B}\big[\gamma\cap B_r(0)\neq\emptyset\big]\;\simeq\;C\,r^{\Db}\,\big|\sin(\theta/2)\big|^{d},
\qquad r\to0,\qquad \Db=d-\dF.
\label{eq:intro-conj}
\end{equation}
The exponent $d$ of the small-angle behaviour is the dimension of the stress tensor; the conjecture
is that the leading term of the OPE determines the whole angular dependence. This holds in $d=2$,
where it follows from $\mathrm{SLE}_{8/3}$, and for Brownian excursions in every dimension, but it
is a genuine prediction in $d=3$. Assuming conformal covariance, \eqref{eq:intro-conj} is equivalent
to the statement that the boundary--bulk--boundary correlation function is a single power
$\chi^{d/2}$ of the conformal cross-ratio. This form predicts the visiting probability of any small
ball in $\B$ (Section~\ref{sec:covariance}); since the extension from the centre to an arbitrary point
uses only global conformal covariance, checking it on off-centred balls is a test of conformal
invariance of the walk. In the limit of boundary points it also predicts the probability
$\simeq K_K\,(\varepsilon Y)^d$ to visit a small set of shape $K$ and size $\varepsilon$ attached to a boundary point
(Section~\ref{sec:bdry-conj}).

In Section~\ref{sec:numerics} we test these predictions by Monte Carlo simulations of lattice walks
in balls on the square, cubic and hypercubic lattices (of radius up to $96.5$ lattice spacings in $d=3$),
together with a random-walk control for which all predictions are exact. The angular exponent
comes out as $3.00\pm0.01$ in $d=3$; the covariant form holds on and off the symmetry axis with
the expected bulk exponent, which supports conformal invariance; and the hitting probabilities of boundary neighbourhoods carry the
exponent $3$ of a boundary operator of dimension three, as the boundary OPE requires.
Section~\ref{sec:conclusion} lists open questions; the main one is to understand why the
restriction property should imply the simple form \eqref{eq:intro-conj}.

Two appendices collect elementary facts on conformal transformations in dimension $d$
(Appendix~\ref{app:conformal}) and the numerical methods (Appendix~\ref{app:numerics}).

%%%% ---- sec2_restriction.tex ----
%======================================================================
\section{The restriction property in field theory}
\label{sec:restriction}
%======================================================================

\subsection{Self-avoiding walks}
\label{sec:saw}

Let $D\subset\R^d$ be a domain and $\mathfrak a\Z^d\cap D$ its discretisation with mesh $\mathfrak a$. Fix two marked
points $x_0$ and $x_\infty$, either on the boundary $\partial D$ or in the bulk. The SAW measure from
$x_0$ to $x_\infty$ in $D$ assigns to each self-avoiding nearest-neighbour path $\gamma$ from $x_0$
to $x_\infty$ in $D$ the weight $z^{|\gamma|}$, where $|\gamma|$ is the number of steps, so that
\begin{equation}
\PP_{x_0,x_\infty;D}[\gamma]=\frac{z^{|\gamma|}}{Z_{x_0,x_\infty;D}},\qquad
Z_{x_0,x_\infty;D}=\sum_{\gamma:\,x_0\to x_\infty,\ \gamma\subset D} z^{|\gamma|}.
\label{eq:saw-measure}
\end{equation}
When the marked points are fixed, we abbreviate $\PP_{x_0,x_\infty;D}$ and $Z_{x_0,x_\infty;D}$ as $\PP_D$ and
$Z_D$. The walk is critical at $z=z_c=1/\mu$, where $\mu$ is the connective constant of the lattice. The
measure is called chordal, radial or bulk-to-bulk according to whether both, one or none of the
marked points lie on the boundary. In the scaling limit at $z=z_c$, partition functions become
correlation functions of fields that create the end points of the walk. For the chordal ensemble,
\begin{equation}
Z_{x_0,x_\infty;D}\simeq \mathfrak a^{2\hd}\,\la\Psid(x_\infty)\,\Psid(x_0)\ra_D ,
\label{eq:Z-chordal}
\end{equation}
where $\Psid$ is the boundary field that creates a walk emerging from a boundary point, and
$\hd$ is its scaling dimension. In $d=2$, $\hd=h_{1,2}=5/8$ \cite{LSW-SAW}; in $d=3$, $2\hd=2.66$ is
the exponent of the two-point function of the polymer end at a wall, $2\hd=d-2+\eta_\parallel$
(Appendix~\ref{app:num-checks}). Similarly, the radial and bulk-to-bulk partition sums scale as
$\mathfrak a^{\hd+\Delta_\diamond}\la\Phid(x_\infty)\Psid(x_0)\ra_D$ and $\mathfrak a^{2\Delta_\diamond}\la\Phid\Phid\ra_D$, where
$\Phid$ is the bulk field, of dimension $\Delta_\diamond$, from which a single strand emerges. Probabilities
of events are ratios of partition functions, hence ratios of correlation functions.

\subsection{Restriction property and conditioning fields}
\label{sec:conditioning}

Let $\PP_D$ be the SAW measure \eqref{eq:saw-measure} in $D$ and $A\subset D$ a subset not containing
the marked points. The restriction property states that the walk in $D$ conditioned not to visit $A$
is distributed as the walk in $D\setminus A$:
\begin{equation}
\PP_D\big[\,E\;\big|\;\gamma\cap A=\emptyset\,\big]
:=\frac{\PP_D\big[E\ \&\ \gamma\cap A=\emptyset\big]}{\PP_D\big[\gamma\cap A=\emptyset\big]}
=\PP_{D\setminus A}\big[E\big],
\label{eq:restriction}
\end{equation}
for every event $E$. The proof is immediate from \eqref{eq:saw-measure}. First,
\begin{equation*}
\PP_D[\gamma\cap A=\emptyset]=\frac{1}{Z_D}\sum_{\gamma\subset D,\ \gamma\cap A=\emptyset}z^{|\gamma|}=\frac{Z_{D\setminus A}}{Z_D}.
\end{equation*}
Then, with $\one_E$ the indicator of $E$,
\begin{equation}
\PP_D\big[E\,\big|\,\gamma\cap A=\emptyset\big]
=\frac{Z_D}{Z_{D\setminus A}}\cdot\frac{1}{Z_D}\sum_{\gamma\subset D}\one_E\,\one_{\gamma\cap A=\emptyset}\,z^{|\gamma|}
=\frac{1}{Z_{D\setminus A}}\sum_{\gamma\subset D\setminus A}\one_E\,z^{|\gamma|}
=\PP_{D\setminus A}[E].
\label{eq:restriction-proof}
\end{equation}
The proof only uses the fact that the weight of a path does not depend on the domain. Restriction
therefore holds in any dimension and at any fugacity. It also holds for other ensembles with local,
domain-independent weights, for instance random-walk excursions, whose scaling limit, the Brownian
excursion, satisfies restriction in every dimension (with exponent $1$ in $d=2$ \cite{LSW-restriction}).
What singles out the SAW in $d=2$ is restriction together with conformal invariance and simplicity
of the curve \cite{LSW-restriction}. We shall use the random walk as a control in the
numerical tests of Section~\ref{sec:numerics}.

To translate \eqref{eq:restriction} into field theory, we associate with every subset $A\subset D$
the non-local observable, or \emph{conditioning field},
\begin{equation}
\Phi_A:=\one_{\gamma\cap A\neq\emptyset},\qquad\text{so that}\quad \one_{\gamma\cap A=\emptyset}=1-\Phi_A,
\label{eq:PhiA}
\end{equation}
and $\PP_D[\gamma\cap A=\emptyset]=1-\la\Phi_A\ra_D$, where $\la\cdots\ra_D:=\EE_D[\cdots]$ denotes the
expectation in $D$. Writing the event $E$ as an
observable $\mathcal O=\one_E$ and rearranging \eqref{eq:restriction}, the restriction property takes
the form
\begin{equation}
\boxed{\;\la\mathcal O\ra_D-\la\mathcal O\ra_{D\setminus A}
=\la\mathcal O\,\Phi_A\ra_D-\la\Phi_A\ra_D\,\la\mathcal O\ra_{D\setminus A}\;}
\label{eq:fundamental}
\end{equation}
for every observable $\mathcal O$ (by linearity, not only indicators). We call \eqref{eq:fundamental}
the fundamental relation. It is non-linear in the expectation values, and it relates correlation
functions in two different domains. Since the walk in $D\setminus A$ does not touch $A$, the boundary
condition on the new boundary $\partial A$ is the same `no-touch' boundary condition as on $\partial D$.

The conditioning fields obey simple algebraic rules. Since $\one_{\gamma\cap(A\cup B)=\emptyset}
=\one_{\gamma\cap A=\emptyset}\,\one_{\gamma\cap B=\emptyset}$, one has $1-\Phi_{A\cup B}=(1-\Phi_A)(1-\Phi_B)$,
i.e.
\begin{equation}
\Phi_{A\cup B}=\Phi_A+\Phi_B-\Phi_A\Phi_B ,
\label{eq:union}
\end{equation}
where $\Phi_A\Phi_B$ conditions the walk to visit both $A$ and $B$; if $B\subset A$, then
$\Phi_A\Phi_B=\Phi_B$. These relations are exact on the lattice. In the continuum they have to be
handled with care when $A$ and $B$ touch, since products of fields at coinciding points may be
singular. The multiplicative structure \eqref{eq:union} is what makes the fundamental relation
consistent with the composition of restrictions, $D\setminus(A\cup B)=(D\setminus B)\setminus A$: solving
\eqref{eq:fundamental} for $\la\mathcal O\ra_{D\setminus A}$ and applying it in $D\setminus B$ and then in $D$
gives
$\la\mathcal O\ra_{D\setminus(A\cup B)}=(\la\mathcal O\ra_D-\la\mathcal O\Phi_{A\cup B}\ra_D)/(1-\la\Phi_{A\cup
B}\ra_D)$, symmetrically in $A$ and $B$, precisely because of \eqref{eq:union}.

If $\delta A$ is a small set adjacent to $A$ with $A\cap\delta A=\emptyset$,
\eqref{eq:union} gives the exact deformation equation
\begin{equation}
\delta\Phi_A:=\Phi_{A\cup\delta A}-\Phi_A=(1-\Phi_A)\,\Phi_{\delta A}.
\label{eq:deformation-PhiA}
\end{equation}
One may also deform $A$ by moving its boundary $\partial A$, which deforms the domain $D\setminus A$
(see the end of Section~\ref{sec:pinching}).

\subsection{The pinching field and the fractal dimension}
\label{sec:pinching}

The conditioning field of a small ball becomes a local field when the ball shrinks. The fractal
dimension $\dF$ of the walk can be defined by box counting: if $N(\varepsilon)$ balls of radius
$\varepsilon$ are needed to cover a walk of macroscopic extension $L$, then $N(\varepsilon)\asymp
(L/\varepsilon)^{\dF}$. The probability that the walk visits a given ball $B_\varepsilon(x)$ is of
the order of the ratio of $N(\varepsilon)$ to the number $(L/\varepsilon)^d$ of balls needed to
cover the domain, so that
\begin{equation}
\la\Phi_{B_\varepsilon(x)}\ra_D=\PP_D\big[\gamma\cap B_\varepsilon(x)\neq\emptyset\big]\asymp
\varepsilon^{d-\dF}.
\label{eq:boxcounting}
\end{equation}
We therefore define the \emph{pinching field}
\begin{equation}
\Phib(x):=\lim_{\varepsilon\to0}\varepsilon^{-\Db}\,\Phi_{B_\varepsilon(x)},\qquad \Db=d-\dF>0,
\label{eq:pinching}
\end{equation}
which conditions the walk to visit (the neighbourhood of) the point $x$. Its scaling dimension is
$\Db$; equivalently, $\dF=d-\Db$. In $d=2$, $\dF=4/3$ and $\Db=2/3$; in $d=3$, $\dF=1/\nu$ and
$\Db=3-1/\nu=1.298153(1)$; for $d\geq4$, $\dF=2$ and $\Db=d-2$ (with logarithmic corrections at
$d=4$). Geometrically, $\Phib(x)$ inserts two germs of curve emerging from $x$; in the $O(n\to0)$
language it is the energy operator, of dimension $d-1/\nu$ \cite{deGennes72}. For small
$\varepsilon$, the fundamental relation \eqref{eq:fundamental} with $A=B_\varepsilon(x)$ becomes, to
leading order,
\begin{equation}
\la\mathcal O\ra_D-\la\mathcal O\ra_{D\setminus B_\varepsilon(x)}\simeq\varepsilon^{\Db}\,
\Big(\la\mathcal O\,\Phib(x)\ra_D-\la\Phib(x)\ra_D\,\la\mathcal O\ra_D\Big),
\label{eq:bulk-restriction}
\end{equation}
for $\mathcal O$ supported away from $x$; we used $\la\mathcal O\ra_{D\setminus
B_\varepsilon(x)}=\la\mathcal O\ra_D+O(\varepsilon^{\Db})$ on the right-hand side. A bulk restriction
is thus not smooth in the size of the removed set: it scales with the non-integer exponent $\Db$.

The size of the removed ball can also be varied by moving its boundary, i.e.\ by deforming the domain
$D\setminus B_\varepsilon(x)$. As recalled in Section~\ref{sec:deformation}, such a deformation is
implemented by an insertion of the stress tensor on $\partial B_\varepsilon(x)$, on the side of
$D\setminus B_\varepsilon(x)$. Varying $\varepsilon$ amounts to a dilatation centred at $x$, generated by
the current $j_\mu=T_{\mu\nu}(y-x)^\nu$, which is conserved when $T_{\mu\nu}$ is conserved and traceless.
Its flux through a sphere $S_\rho$ of radius $\rho>\varepsilon$ centred at $x$ is
$\rho\int_{S_\rho}\dd s\,\Tnn$, and shrinking $S_\rho$ to $\partial B_\varepsilon(x)$ gives
$\varepsilon\partial_\varepsilon\Phi_{B_\varepsilon(x)}$. Inside correlation functions this reproduces
the scaling $\varepsilon\partial_\varepsilon\Phi_{B_\varepsilon(x)}\simeq\Db\,\Phi_{B_\varepsilon(x)}$
implied by \eqref{eq:bulk-restriction}, and the deformation equations obtained from
\eqref{eq:fundamental} by varying $\varepsilon$ reduce to it. So far we have not found deformation
equations that give information beyond scaling; finding them is part of the open problem of
Section~\ref{sec:conclusion}.

Finally, the OPE of two pinching fields follows from their geometric meaning: as $x_1\to x_2$, a
single walk visits the neighbourhoods of both points either during one passage, giving
$|x_1-x_2|^{-\Db}\,\Phib(x_2)$, or during two distinct passages, giving an irrelevant four-leg field
$\Phibb(x_2)$ localised at an approximate double point. Besides these two fields and their descendants,
the OPE contains further fields of higher dimension, for instance the six-leg field localised at an
approximate triple point (three distinct passages), which is even more irrelevant than $\Phibb$.

\subsection{Domain deformations and the stress tensor}
\label{sec:deformation}

We recall how deformations of the domain are implemented in statistical field theory by the stress
tensor $T_{\mu\nu}$, mainly to fix notation and signs \cite{Cardy84,McAvityOsborn,Cardy-BCFT}. In a
local field theory on $D$, $T_{\mu\nu}$ is symmetric and conserved, and traceless at a critical
point. The natural boundary condition is that the mixed tangent--normal component vanishes on the
boundary, $T_{tn}(s):=t^\mu n^\nu T_{\mu\nu}(s)=0$ for $s\in\partial D$, where $n$ is the outward
unit normal and $t$ any tangent vector. In a Hamiltonian picture $T_{tn}$ is the flux of momentum
through the boundary; equivalently, diffeomorphisms tangent to $\partial D$ do not change the
domain and must leave correlation functions unchanged \cite{Cardy84}.

Let $D_\varepsilon\subset D$ be obtained by moving each boundary point $s$ inwards by a small
distance $\varepsilon(s)\geq0$ along the normal. Then, to first order,
\begin{equation}
\la\mathcal O\ra_{D_\varepsilon}-\la\mathcal O\ra_D
=-\int_{\partial D}\!\dd s\;\varepsilon(s)\,\Big(\la\mathcal O\,\Tnn(s)\ra_D-\la\Tnn(s)\ra_D\,\la\mathcal O\ra_D\Big)+O(\varepsilon^2),
\label{eq:deformation}
\end{equation}
where $\Tnn:=n^\mu n^\nu T_{\mu\nu}$ and $\dd s$ is the surface element on $\partial D$. This follows
from implementing the deformation by a diffeomorphism that reduces to the normal displacement on
$\partial D$: by conservation of $T_{\mu\nu}$ the variation of the action is a boundary term, in
which only $\Tnn$ survives because $T_{tn}=0$. We fix the sign of $\Tnn$ by \eqref{eq:deformation}.
With this convention, applying \eqref{eq:deformation} to the partition function gives
$\delta\log Z_D=-\int\dd s\,\varepsilon(s)\la\Tnn(s)\ra_D$: $\la\Tnn\ra_D$ is the pressure
exerted on the boundary (in units of $k_BT$), which is positive for a walk pushed away from the
wall. Being conserved, the stress tensor has the protected dimension $d$. On the boundary, $\Tnn$ is
therefore a boundary scalar of dimension $d$, the displacement operator of boundary CFT
\cite{McAvityOsborn,Billo16}.

\subsection{Boundary restriction and the stress tensor}
\label{sec:bdry-restriction}

Let now $A_\varepsilon=\{s-t\,n(s):\ s\in\partial D,\ 0\leq t<\varepsilon(s)\}$ be a thin shell
attached to the boundary, so that $D\setminus A_\varepsilon=D_\varepsilon$. The fundamental relation
\eqref{eq:fundamental} with $A=A_\varepsilon$ reads $\la\mathcal O\ra_D-\la\mathcal
O\ra_{D_\varepsilon}=\la\mathcal O\,\Phi_{A_\varepsilon}\ra_D-\la\Phi_{A_\varepsilon}\ra_D\la\mathcal
O\ra_D+O(\varepsilon^2)$, since $\la\Phi_{A_\varepsilon}\ra_D=O(\varepsilon)$. Comparing with
\eqref{eq:deformation} for all observables $\mathcal O$ (and using $\la\Phi_{A_\varepsilon}\ra_D=1-Z_{D_\varepsilon}/Z_D$ to fix
the constant), we obtain the identification
\begin{equation}
\boxed{\;\Phi_{A_\varepsilon}=\int_{\partial D}\!\dd s\;\varepsilon(s)\,\Tnn(s)+O(\varepsilon^2)\;}
\label{eq:boundary-restriction}
\end{equation}
valid inside correlation functions, for infinitesimal subsets attached to the boundary. In words:
\emph{conditioning the walk to visit an infinitesimal neighbourhood of the boundary is the same as
deforming the domain, and the corresponding conditioning field is the normal--normal component of
the stress tensor.}

Two remarks are in order. First, contrary to bulk restrictions \eqref{eq:bulk-restriction}, boundary
restrictions are smooth (linear) in the size $\varepsilon$ of the removed set. Second, for a small set $x+\varepsilon K$ of fixed shape $K$ attached at a boundary point $x$ (a
half-ball, a thin plate, \dots) the same reasoning, together with scale invariance, gives
\begin{equation}
\Phi_{x+\varepsilon K}\simeq\kappa_K\,\varepsilon^{d}\,\Tnn(x)+\cdots,
\label{eq:bdry-shape}
\end{equation}
with a shape-dependent constant $\kappa_K$. In $d=2$, with the stress tensor normalised as usual in
CFT, $\kappa_K\varepsilon^2$ is the half-plane capacity of the set
\cite{FriedrichWerner02,FriedrichWerner03}: for chordal $\mathrm{SLE}_{8/3}$ in $\Hh$ from $0$ to $\infty$
and a small hull $A$ at $x$, the restriction formula gives $\PP_{0,\infty;\Hh}[\gamma\cap A\neq\emptyset]\simeq\hd\,
\hcap(A)/x^2=\hcap(A)\,\la\Psid(0)T(x)\Psid(\infty)\ra_\Hh/\la\Psid(0)\Psid(\infty)\ra_\Hh$.

The identification \eqref{eq:boundary-restriction} is the key input of the next section.

%%%% ---- sec3_ope.tex ----
%======================================================================
\section{Boundary operator product expansions and conjectures}
\label{sec:ope}
%======================================================================

\subsection{The boundary OPE of the pinching field}
\label{sec:ope-pinching}

When a small ball $A=B_\varepsilon(x)$ approaches the boundary, the conditioning field $\Phi_A$
forces the walk to visit a neighbourhood of a boundary point. By the identification
\eqref{eq:boundary-restriction}, conditioning on such visits is a deformation of the domain, and it
is implemented by the stress tensor. Hence, as the bulk point $x$ approaches the boundary point
$x_0\in\partial D$, the pinching field decomposes on $\Tnn(x_0)$:
\begin{equation}
\boxed{\;\Phib(x)\;\simeq\;C_{\bullet T}\,\big|n\cdot(x-x_0)\big|^{\dF}\,\Tnn(x_0)+\cdots,\qquad x\to x_0\;}
\label{eq:ope-pinching}
\end{equation}
where the dots stand for descendants of $\Tnn$ and for boundary fields of higher dimension. The
power of the distance $y=|n\cdot(x-x_0)|$ follows from dimensional analysis: $\Tnn$ has dimension
$d$ and $\Phib$ has dimension $\Db$, so the prefactor has dimension $d-\Db=\dF$.

The peculiarity of \eqref{eq:ope-pinching} is the absence of the identity. A walk with its end points
away from $x_0$ does not touch the boundary, so $\la\Phib(x)\ra_D\to0$ when $x\to x_0$. The leading
boundary operator is then the first one with non-zero one-point function, which by
\eqref{eq:boundary-restriction} is $\Tnn$. In particular, the probability that the walk visits a
small ball of radius $\varepsilon$ at distance $y$ from the boundary vanishes as
$\varepsilon^{\Db}y^{\dF}$ when $y\to0$. In boundary CFT, the bulk-to-boundary expansion of a scalar
generically contains the displacement operator $\Tnn$ \cite{McAvityOsborn,Billo16}; what restriction
adds is the absence of the identity and the interpretation of $\Tnn$ as a conditioning field.

\paragraph{Two-dimensional check.} For chordal $\mathrm{SLE}_\kappa$ in the upper half-plane
$\Hh$ from $0$ to $\infty$, the Green function, i.e.\ the normalised limit of $\varepsilon^{\dF-2}$
times the probability of visiting $B_\varepsilon(z)$, is \cite{LawlerRezaei}
\begin{equation}
G_{\Hh}(z)=\hat c_\kappa\,(\mathrm{Im}\,z)^{\dF-2}\,(\sin\arg z)^{8/\kappa-1},\qquad \dF=1+\kappa/8 .
\label{eq:sle-green}
\end{equation}
As $y=\mathrm{Im}\,z\to0$ at fixed $x=\mathrm{Re}\,z\neq0$, $G_{\Hh}\simeq\hat
c_\kappa\,y^{\dF-2+8/\kappa-1}|x|^{1-8/\kappa}$. The boundary operator that appears has dimension
$h_{1,3}=8/\kappa-1$, the boundary two-leg dimension. For $\kappa=8/3$ (SAW, $c=0$) one has
$h_{1,3}=2$, $\dF=4/3$, and $G_{\Hh}\simeq\hat c\,y^{\dF}x^{-2}$, which is \eqref{eq:ope-pinching}:
$y^{\dF}$ times the three-point function $\la\Psid(0)T(x)\Psid(\infty)\ra_\Hh/\la\Psid(0)\Psid(\infty)\ra_\Hh
\propto x^{-2}$ of a boundary field of dimension $2$. The coincidence $h_{1,3}=2$ happens only at
$\kappa=8/3$, the restriction value. The Ward identities applied to \eqref{eq:ope-pinching} force
$c=0$ and reproduce the power $y^{\dF}$ with $\dF=2-\Db$, but do not fix $\dF$ (see the end of
Section~\ref{sec:ope-boundary}).

\subsection{The OPE of the boundary fields}
\label{sec:ope-boundary}

Consider now the chordal walk between two boundary points $a$ and $b$, and let $b\to a$. The walk
becomes a short excursion near $a$. The probability that it reaches a set $A$ at finite distance
vanishes, and, seen from far away, the excursion acts on the rest of the system as a small
deformation of the domain near $a$. By \eqref{eq:boundary-restriction} we therefore expect the
boundary OPE
\begin{equation}
\boxed{\;\Psid(a)\,\Psid(b)\;\simeq\;|a-b|^{-2\hd}\Big(1+C_{\diamond\diamond T}\,|a-b|^{d}\,\Tnn(a)+\cdots\Big),\qquad b\to a\;}
\label{eq:ope-psipsi}
\end{equation}
The identity term carries the partition function of short walks; the first non-trivial term is a
boundary field of dimension $d$. Since $\PP_{a,b;D}[\gamma\cap A\neq\emptyset]=1-Z_{a,b;D\setminus
A}/Z_{a,b;D}$, eq.~\eqref{eq:ope-psipsi} gives
\begin{equation}
\PP_{a,b;D}\big[\gamma\cap A\neq\emptyset\big]\;\simeq\;C_{\diamond\diamond T}\,|a-b|^{d}\,
\Big(\la\Tnn(a)\ra_D-\la\Tnn(a)\ra_{D\setminus A}\Big),\qquad b\to a .
\label{eq:excursion-hit}
\end{equation}
Geometrically, the field multiplying $|a-b|^d$ is the boundary two-leg field $\Psi_\vee$ (two strands
leaving the boundary near $a$), and \eqref{eq:ope-psipsi} states that its dimension $h_\vee$ equals $d$.
Conformal covariance gives a second argument for this value. Take for $A$ a small set $s+\varepsilon K$
attached at another boundary point $s$. By \eqref{eq:bdry-shape},
\begin{equation*}
\PP_{a,b;D}\big[\gamma\cap(s+\varepsilon K)\neq\emptyset\big]\simeq\kappa_K\varepsilon^d\,
\frac{\la\Psid(a)\,\Tnn(s)\,\Psid(b)\ra_D}{\la\Psid(a)\,\Psid(b)\ra_D}.
\end{equation*}
As $b\to a$, the identity
term of the OPE of $\Psid(a)\Psid(b)$ does not contribute, since without a walk no set is visited, and the
probability becomes proportional to $\kappa_K\varepsilon^d|a-b|^{h_\vee}\la\Psi_\vee(a)\Tnn(s)\ra_D$, which is
non-zero. A two-point function of boundary scalars can be non-zero only if their dimensions are equal,
so that $h_\vee=d$. In $d=2$ this is the
known value $\tilde x_2=2$ of the boundary two-leg (watermelon) exponent of the SAW \cite{Duplantier-LesHouches};
for the Brownian excursion in any $d$ it is the dimension of $(\partial_n\phi)^2$.

\paragraph{Two-dimensional check.} For chordal $\mathrm{SLE}_{8/3}$ in $\Hh$ and a hull $A$ away
from $a,b\in\R$, the restriction formula \cite{LSW-restriction} gives
$\PP_{a,b;\Hh}[\gamma\cap A=\emptyset]=\big(g_A'(a)g_A'(b)(b-a)^2/(g_A(b)-g_A(a))^2\big)^{\hd}$,
$\hd=5/8$, where $g_A:\Hh\setminus A\to\Hh$ is a conformal map fixing $\infty$. Expanding in
$b-a$, the ratio in brackets is $1+\frac16(b-a)^2Sg_A(a)+O(|b-a|^3)$, so that
\begin{equation}
\PP_{a,b;\Hh}\big[\gamma\cap A\neq\emptyset\big]=-\frac{\hd}{6}\,(b-a)^2\,Sg_A(a)+O(|b-a|^3),
\label{eq:schwarzian}
\end{equation}
where $Sg=g'''/g'-\tfrac32(g''/g')^2$ is the Schwarzian derivative, and $-Sg_A(a)/6$
is the mass of Brownian bubbles at $a$ that hit $A$ \cite{LSW-restriction}. The exponent is $2=d$, as
in \eqref{eq:excursion-hit}. This is also what CFT gives: the OPE of two boundary primaries of
weight $\hd$ is $\Psid(a)\Psid(b)=(b-a)^{-2\hd}\big(1+\tfrac{2\hd}{c}(b-a)^2T(a)+\cdots\big)$, and
$\la T(a)\ra_{\Hh\setminus A}-\la T(a)\ra_{\Hh}=\tfrac{c}{12}Sg_A(a)$, so that the analogue of
\eqref{eq:excursion-hit} gives $-\tfrac{\hd}{6}(b-a)^2Sg_A(a)$, independently of $c$.

\paragraph{Two-dimensional consequences.} In $d=2$ the boundary OPE \eqref{eq:ope-pinching} can be
analysed with the Virasoro algebra \cite{Bernard-notes,He-notes,He26}. In $\Hh$, write
$\Phib(z,\bar z)=\phi_\bullet(z)\phi_\bullet(\bar z)$ with chiral weights $\Db/2$, and
$\phi_\bullet(z)\phi_\bullet(\bar z)\simeq C\,y^{\dF}\big(T(x)+\beta\,y\,\partial T+\beta_1y^2\partial^2T+\beta_2y^2(L_{-2}T)+\cdots\big)$.
The Ward identities give: (i) at leading order, the power $y^{\dF}$ with $\dF=2-\Db$, and $c=0$, since the
central term multiplies the identity, which is absent from the OPE; (ii) $\beta=0$; (iii) $\beta_1=(3\Db-1)/22$ and
$\beta_2=-(5\Db+2)/11$. They fix the boundary OPE but not $\dF$. If one assumes in addition that
$\la\Psid(0)\Phib(z)\Psid(\infty)\ra_\Hh/\la\Psid(0)\Psid(\infty)\ra_\Hh=y^{-\Db}\chi$ exactly, with $\chi=y^2/(x^2+y^2)$ (the single-power form of
Section~\ref{sec:covariance}), the order $y^2$ gives $\Db+2\hd+5\hd\Db=4$, and the order $y^4$ (computed in
the Verma module of $T$ at $c=0$, whose level-three null vector decouples) leaves four solutions,
$(\hd,\Db)\in\{(\frac58,\frac23),(\frac13,\frac54),(2,0),(0,4)\}$ \cite{He-notes,He26,Bernard-Agay}. Only the first, the
SAW, has $1\leq\dF<2$. In $d=2$, restriction ($c=0$, $h_T=2$), Virasoro symmetry and the single-power
property thus determine the fractal dimension.

\subsection{The probability to visit a centred ball}
\label{sec:conjecture}

Let $\B\subset\R^d$ be the unit ball, $a\in\partial\B$ its north pole ($\theta=0$), $b\in\partial\B$
the point of polar angle $\theta\in[0,\pi]$ and azimuth $\varphi$, and $\PP_{a,b;\B}$ the law of the
chordal SAW $\gamma$ from $a$ to $b$ in $\B$ (Fig.~\ref{fig:geometry}). For a small ball
$B_r(0)$ at the centre, \eqref{eq:pinching} gives
\begin{equation}
\PP_{a,b;\B}\big[\gamma\cap B_r(0)\neq\emptyset\big]\simeq r^{\Db}\,F_d(\theta),\qquad
F_d(\theta)=\frac{\la\Psid(a)\,\Phib(0)\,\Psid(b)\ra_\B}{\la\Psid(a)\,\Psid(b)\ra_\B}.
\label{eq:Fd}
\end{equation}
The function $F_d$ has the following properties.
\begin{enumerate}
\item[(i)] \emph{Symmetry.} $F_d$ does not depend on $\varphi$: the ball $\B$ and $B_r(0)$ are
invariant under rotations about the axis through $a$ and $0$. Hence $F_d$ is a function on the
sphere $\partial\B\ni b$ invariant under the rotations fixing $a$, i.e.\ a function of
\begin{equation}
u:=\sin^2(\theta/2)=\tfrac14|a-b|^2\in[0,1],
\label{eq:u}
\end{equation}
where $|a-b|$ is the Euclidean distance in $\R^d$ (here, the length of the chord from $a$ to $b$).
In terms of $\theta$, this means $2\pi$-periodicity and parity, $(\theta,\varphi)\sim(-\theta,\varphi+\pi)$.
\item[(ii)] \emph{Regularity.} $F_d$ is a smooth function of $b\in\partial\B\setminus\{a\}$. In
particular it is smooth at the south pole $\theta=\pi$, i.e.\ a smooth function of $u$ at $u=1$,
where it is expected to be maximal (antipodal end points).
\item[(iii)] \emph{Small angles.} $F_d(\theta)\to0$ as $\theta\to0$, as
\begin{equation}
F_d(\theta)\simeq C'\,\theta^{\,d},\qquad\theta\to0 .
\label{eq:small-angle}
\end{equation}
Indeed, by \eqref{eq:excursion-hit} with $A=B_r(0)$, and \eqref{eq:bulk-restriction} applied to
$\mathcal O=\Tnn(a)$,
$\PP_{a,b;\B}[\gamma\cap B_r(0)\neq\emptyset]\simeq C_{\diamond\diamond T}\,|a-b|^d\,r^{\Db}\,
\la\Tnn(a)\,\Phib(0)\ra^{\conn}_\B$, where $\la XY\ra^{\conn}:=\la XY\ra-\la X\ra\la Y\ra$; the last factor
does not depend on $a$ by symmetry. The
exponent $d$ is the dimension of the stress tensor.
\end{enumerate}
The simplest function of $u$ with these properties is $u^{d/2}$, which is smooth at $u=1$ and
maximal there. We are thus led to the following conjecture.

\begin{conjecture}[visiting probability of a centred ball]\label{conj:centre}
For the chordal SAW in the unit ball of $\R^d$ from the north pole to the boundary point at polar
angle $\theta$,
\begin{equation}
\boxed{\;\PP_{a,b;\B}\big[\gamma\cap B_r(0)\neq\emptyset\big]\;\simeq\;C\,r^{\Db}\,\big|\sin(\theta/2)\big|^{d},\qquad r\to0.\;}
\label{eq:conj-centre}
\end{equation}
\end{conjecture}
\noindent In words, the leading term \eqref{eq:small-angle} of the boundary OPE determines the
angular dependence at all angles. Table~\ref{tab:dims} lists the status of \eqref{eq:conj-centre} for
the first values of $d$.
\begin{itemize}
\item $d=1$: $\B=(-1,1)$ and $\partial\B=\{\pm1\}$, so $\theta\in\{0,\pi\}$. The walk from $+1$ to $-1$
crosses the origin ($F_1(\pi)=1$), the trivial walk with $b=a$ does not ($F_1(0)=0$). The formula is
consistent but empty.
\item $d=2$: exact. With $f(z)=-e^{i\theta/2}(z-1)/(z-e^{i\theta})$, which maps the unit disc $\mathbb D$ onto
$\Hh$ with $1\mapsto0$ and $e^{i\theta}\mapsto\infty$, one has $f(0)=e^{i(\pi-\theta/2)}$,
$|f'(0)|=2\sin(\theta/2)$ and $\mathrm{Im}\,f(0)=\sin(\theta/2)$. The covariance rule
$G_{\mathbb D}(0)=|f'(0)|^{2-\dF}G_{\Hh}(f(0))$ \cite{LawlerRezaei} and \eqref{eq:sle-green} give
$G_{\mathbb D}(0;1,e^{i\theta})=\hat c_\kappa\,2^{2-\dF}\sin^{8/\kappa-1}(\theta/2)$, which is
$\propto\sin^2(\theta/2)$ at $\kappa=8/3$.
\item $d=3$: open. This is the case tested in Section~\ref{sec:numerics}.
\item $d\geq4$: the walk is expected to be Brownian (Section~\ref{sec:intro}; proved for $d\geq5$
\cite{HaraSlade}, logarithmic corrections at $d=4$). For the Brownian excursion in $\B$ from $a$ to $b$, the
occupation density at $x$ is proportional to $P(x,a)P(x,b)/H(a,b)$, with $P(x,a)=(1-|x|^2)/(\sigma_d|x-a|^d)$
the Poisson kernel, $H(a,b)=2/(\sigma_d|a-b|^d)$ the boundary excursion kernel and
$\sigma_d=2\pi^{d/2}/\Gamma(d/2)$ \cite{Lawler-book}. At $x=0$ this is
$|a-b|^d/(2\sigma_d)=2^{d-1}\sin^d(\theta/2)/\sigma_d$. The occupation density thus has exactly the
angular law of \eqref{eq:conj-centre}, in every dimension $d\geq1$; for $d\geq3$ the visiting probability of
$B_r(0)$ scales as $r^{d-2}$, and \eqref{eq:conj-centre} holds with $\Db=d-2$.
\end{itemize}

\begin{table}[!htb]
\centering
\begin{tabular}{@{}cllll@{}}
\toprule
$d$ & $\dF$ & $\Db=d-\dF$ & angular law $F_d(\theta)$ & status\\
\midrule
1 & 1 & 0 & $|\sin(\theta/2)|$ at $\theta\in\{0,\pi\}$ & trivial\\
2 & $4/3$ & $2/3$ & $\sin^2(\theta/2)$ & exact ($\mathrm{SLE}_{8/3}$)\\
3 & $1/\nu=1.701847(1)$ & $1.298153(1)$ & $|\sin(\theta/2)|^3$ & conjecture; tested here\\
4 & $2$ & $2$ & $\sin^4(\theta/2)$ & expected (log.\ corrections)\\
$\geq5$ & 2 & $d-2$ & $|\sin(\theta/2)|^d$ & expected (Brownian)\\
\bottomrule
\end{tabular}
\caption{Fractal dimension, dimension of the pinching field and angular law of
Conjecture~\ref{conj:centre} for the first values of $d$. For $d\geq4$ the law is exact for the
Brownian excursion; that the SAW in a ball converges to it is expected but not proved.}
\label{tab:dims}
\end{table}

Two remarks put Conjecture~\ref{conj:centre} in perspective. First, in $d=2$ the single-power form
holds for every $\kappa$, with $F_2\propto\sin^{h_{1,3}}(\theta/2)$, by \eqref{eq:sle-green}; within
CFT it can be derived from the level-two null vector of $\Psid$ together with regularity of the
correlation function at $\chi=1$ \cite{He-notes,He26}. What restriction adds is the value $d$ of the
exponent. Second, the single-power property is restrictive: in $d=2$, Virasoro symmetry together with
the restriction inputs $c=0$ and $h_T=2$, and the assumption that $\la\Psid\Phib\Psid\ra$ is a single
power of the cross-ratio, leave only four solutions for $(\hd,\Db)$, among which $(5/8,2/3)$ is the
only one with $1\leq\dF<2$ (Section~\ref{sec:ope-boundary}).

\subsection{Off-centre points: a test of conformal invariance}
\label{sec:covariance}

Conformal covariance extends Conjecture~\ref{conj:centre} to every point of the ball. For $x\in\B$ and
$a,b\in\partial\B$, the normalised boundary--bulk--boundary correlation function must have the form
\begin{equation}
G_\B(x;a,b):=\frac{\la\Psid(a)\,\Phib(x)\,\Psid(b)\ra_\B}{\la\Psid(a)\,\Psid(b)\ra_\B}
=w(x)^{-\Db}\,F\big(\chi_\B(x;a,b)\big),
\label{eq:GB}
\end{equation}
where $F$ is a function of one variable and
\begin{equation}
w(x)=\frac{1-|x|^2}{2},\qquad \chi_\B(x;a,b)=\frac{w(x)^2\,|a-b|^2}{|x-a|^2\,|x-b|^2}\in(0,1],
\label{eq:chiB}
\end{equation}
with $|x-y|$ the Euclidean distance between $x,y\in\R^d$. The cross-ratio $\chi_\B$ is the only conformal
invariant of one bulk point and two boundary points, and $w(x)$ is the conformal factor that replaces the
distance to the boundary; both are obtained from the corresponding half-space quantities by an inversion
that maps the half-space onto the ball (Appendix~\ref{app:conformal}, eq.~\eqref{eq:chiH}). At the centre, $w(0)=1/2$ and $|a-b|=2\sin(\theta/2)$, so that $\chi_\B(0;a,b)=\sin^2(\theta/2)$
covers $(0,1]$. Given covariance, Conjecture~\ref{conj:centre} is therefore equivalent to
$F(\chi)=C\chi^{d/2}$ for all $\chi\in(0,1]$:

\begin{conjecture}[covariant form]\label{conj:covariant}
For every $x\in\B$,
\begin{equation}
\PP_{a,b;\B}\big[\gamma\cap B_r(x)\neq\emptyset\big]\;\simeq\;C\,\Big(\frac{r}{w(x)}\Big)^{\Db}\,\chi_\B(x;a,b)^{d/2},
\qquad r\to0 .
\label{eq:conj-covariant}
\end{equation}
\end{conjecture}

\noindent The following facts support \eqref{eq:conj-covariant}.
\begin{itemize}
\item In $d=2$, for the map $f$ above, $\mathrm{Im}\,f(z)/|f'(z)|=w(z)$ and
$\sin^2\arg f(z)=\chi_\B(z;1,e^{i\theta})$ at every point of the disc. Hence
$G_{\mathbb D}(z)=\hat c_\kappa\,w(z)^{-(2-\dF)}\chi_\B^{\,h_{1,3}/2}$, i.e.\ $F(\chi)=\chi=\chi^{d/2}$ for
$\kappa=8/3$.
\item For the Brownian excursion in any dimension, identically,
\begin{equation*}
\frac{P(x,a)\,P(x,b)}{H(a,b)}=\frac{2}{\sigma_d}\,w(x)^{-(d-2)}\,\chi_\B(x;a,b)^{d/2}.
\end{equation*}
Conjecture~\ref{conj:covariant}
thus states that the three-dimensional SAW has the \emph{same} function $F$ as Brownian motion, although
$\Db\neq d-2$.
\item Near the boundary, $x\to x_b\in\partial\B$ at depth $\zeta$, one has $w\simeq\zeta$ and
$\chi_\B\simeq\zeta^2Y^2$, with
\begin{equation}
Y=\frac{|a-b|}{|x_b-a|\,|x_b-b|}.
\label{eq:Y}
\end{equation}
Then \eqref{eq:conj-covariant} gives $G_\B\simeq C\zeta^{\dF}Y^d$. This is the boundary OPE
\eqref{eq:ope-pinching}, since the boundary three-point function of a field of dimension $d$ is
$\la\Psid(a)\Tnn(x_b)\Psid(b)\ra_\B/\la\Psid(a)\Psid(b)\ra_\B\propto Y^d$. When $b\to a$ at fixed $x$,
$\chi_\B\propto|a-b|^2$ and $G_\B\propto|a-b|^d$, which is the OPE \eqref{eq:ope-psipsi}. The single
power $\chi^{d/2}$ thus interpolates between the two boundary OPEs. A function
$F=\chi^{d/2}(1+\alpha_1\chi+\cdots)$ would satisfy both limits as well; the conjecture is that there are no
such corrections.
\end{itemize}

\paragraph{Boundary-channel decomposition.} The boundary OPE of $\Phib$ decomposes $F$ on
boundary conformal blocks, one for each boundary field of dimension $h$ that appears in it
\cite{McAvityOsborn,LiendoRastellivanRees}:
\begin{equation}
F(\chi)=\sum_{h}C_{\bullet h}\,C_{\diamond\diamond h}\;g_{h}(\chi),\qquad
g_h(\chi)=\chi^{h/2}\,{}_2F_1\Big(\frac h2,\frac h2;h+\frac{3-d}{2};\chi\Big),
\label{eq:bdry-blocks}
\end{equation}
which follows from summing the boundary descendants of the field. The blocks do not depend on $\Db$. With leading dimension $h=d$, the single power
$\chi^{d/2}$ requires an infinite tower of boundary fields of dimensions $d+2k$, $k\geq0$, with
coefficients fixed by $\chi^{d/2}=\sum_kA_k\,g_{d+2k}(\chi)$:
\begin{equation}
A_k=1,\ -\tfrac25,\ \tfrac{8}{63},\ -\tfrac{16}{429},\dots\ \ (d=2),\qquad
A_k=1,\ -\tfrac34,\ \tfrac{45}{128},\ -\tfrac{35}{256},\dots\ \ (d=3).
\label{eq:Ak}
\end{equation}
In particular $A_1=-d^2/(2(d+3))$. Since the blocks are independent of $\Db$, these are also the coefficients for the
Brownian excursion, where the tower consists of the composite boundary fields $(\partial_n\phi)\,\partial^{2k}(\partial_n\phi)$ of a free
field with Dirichlet boundary conditions. Each block has a branch point at $\chi=1$ where the
correlation function is regular, so that the tower must conspire to cancel the discontinuity
\cite{LauriaLiendovanReesZhao}. A bootstrap formulation along these lines, combining this analyticity
with positivity of probabilities, was proposed in \cite{He-notes,He26}.

\subsection{Boundary points: visiting a small set attached to the boundary}
\label{sec:bdry-conj}

Let now $x_b\in\partial\B$ and let $x_b+\varepsilon K$ be a small set attached at $x_b$ (a half-ball
$B_\varepsilon(x_b)\cap\B$, a thin plate perpendicular to the boundary, \dots). By
\eqref{eq:bdry-shape} and the conformal covariance of boundary three-point functions:

\begin{conjecture}[boundary visits]\label{conj:boundary}
\begin{equation}
\PP_{a,b;\B}\big[\gamma\cap(x_b+\varepsilon K)\neq\emptyset\big]\;\simeq\;\kappa_K\,\varepsilon^d\,
\frac{\la\Psid(a)\,\Tnn(x_b)\,\Psid(b)\ra_\B}{\la\Psid(a)\,\Psid(b)\ra_\B}\;=\;K_K\,(\varepsilon\,Y)^d,
\qquad\varepsilon\to0,
\label{eq:conj-boundary}
\end{equation}
with $Y$ as in \eqref{eq:Y} ($|\cdot|$ the Euclidean distance) and a shape-dependent constant $K_K$.
\end{conjecture}

\noindent Under a conformal map $f$, $Y\to Y/|f'(x_b)|$ while lengths at $x_b$ scale as $|f'(x_b)|$,
so that $\varepsilon Y$ is invariant to leading order. In $d=2$, \eqref{eq:conj-boundary} is exact
with $K_K=\hd\,\hcap(K)$ (Section~\ref{sec:bdry-restriction}), since $\hcap(x_b+\varepsilon K)=\varepsilon^2\hcap(K)$.
For a half-disc of radius $\varepsilon$ ($K$ the half-disc of radius $1$, $\hcap(K)=1$)
this gives $\PP_{a,b;\mathbb D}\simeq\tfrac58(\varepsilon Y)^2$, and in $\Hh$ with $a=0$ and $b=\infty$,
$\PP_{0,\infty;\Hh}\simeq\tfrac58(\varepsilon/x)^2$;
the same holds for the vertical slit $[x,x+i\sqrt2\varepsilon]$, whose half-plane capacity is also
$\varepsilon^2$ \cite{FriedrichWerner02}. In $d=3$ the shape factor $K_K$ is not universal (it
depends on the shape, and on the lattice orientation for a lattice neighbourhood), but the two
exponents are: in the lattice ball $D_R$ of radius $R$ and at fixed $\varepsilon$ in lattice units,
\eqref{eq:conj-boundary} predicts $\PP_{a,b;D_R}\propto R^{-x_R}\,Y^{p_Y}$ with $p_Y=x_R=3$, the dimension of
the stress tensor. In $d=3$ a one-dimensional slit has zero probability to be hit in the scaling
limit, since $\dF+1<3$; this is why we use two- or three-dimensional sets.

%%%% ---- sec4_numerics.tex ----
%======================================================================
\section{Numerical tests}
\label{sec:numerics}
%======================================================================

\subsection{Lattice ensemble and observables}
\label{sec:num-setup}

We simulate walks in the lattice ball $D_R=\{x\in\Z^d:|x-c|<R\}$, $R$ half-integer, on the square, cubic
and hypercubic lattices. A walk starts from a site $a$ just outside $D_R$ near the north pole, runs inside
$D_R$ and stops at the first site $b\neq a$ outside $D_R$; a walk of $n$ steps has weight $z_c^n$, with
$z_c=1/\mu$ the critical fugacity \cite{JacobsenScullardGuttmann,Clisby13,OwczarekPrellberg}. Conditioned on
its exit point $b$, this is the chordal SAW measure \eqref{eq:saw-measure} from $a$ to $b$ in $D_R$, up to a
modification at the start site (Appendix~\ref{app:num-ensemble}). A single run thus samples all exit points
at once, and the restriction property holds exactly. Walks are generated by a pruned-enriched Rosenbluth
method (PERM) \cite{Grassberger97,HsuNadlerGrassberger} with an importance function adapted to the ball.
To average over the embedding of the sphere in the lattice, the centre $c$ is drawn uniformly in the unit
cell for each batch of walks (random embedding; $c=0$ in the fixed embedding), and the probe configurations
are randomly rotated (Appendix~\ref{app:numerics}).
Two controls are processed by the same code and analysis: the 2D SAW, for which all predictions are exact,
and the 3D simple random walk (critical fugacity $z_c=1/6$). The latter satisfies the restriction property, and its scaling
limit, the Brownian excursion, satisfies Conjectures~\ref{conj:centre}--\ref{conj:boundary} exactly, with
$\Db=1$ and $2\hd=3$. The controls calibrate the lattice and finite-size systematics of the method.

The observables are the following.
\begin{itemize}
\item[(O1)] \emph{Occupation density near the centre}, $\rho_R(r,\theta)=\EE[\#\{i:|\gamma_i-c|<r\}\,|\,\theta]
\,/\,\#\{x\in\Z^d:|x-c|<r\}$ for $r=1,\dots,4$ lattice units, as a function of the exit angle $\theta$.
\item[(O2)] \emph{Occupation densities of probe balls} of radius $r_p\approx0.06\,R$: 13 on the symmetry
axis, at $c+zR\,e$ with $z=j/8$, $|j|\leq6$, and five rings off the axis.
\item[(O3)] \emph{Hitting probabilities of boundary neighbourhoods}: the probability that the walk visits
a site within distance $\varepsilon=2,3,4,6,8$ of a boundary point $x_b$, for grids of up to $4388$
boundary points covering the sphere.
\item[(O4)] \emph{Density profile near the wall}, at depth $<R/4$.
\end{itemize}
Occupation densities and visiting probabilities are governed by the same scaling field $\Phib$ and have
the angular dependence \eqref{eq:Fd} (a standard scaling assumption, checked in $d=2$); we use densities
because they do not saturate. Errors are jackknife errors inflated by a factor $1.3$
(Appendix~\ref{app:num-analysis}).

\subsection{Angular law at the centre}
\label{sec:num-centre}

\begin{figure}[!htb]
\centering
\includegraphics[width=0.62\textwidth]{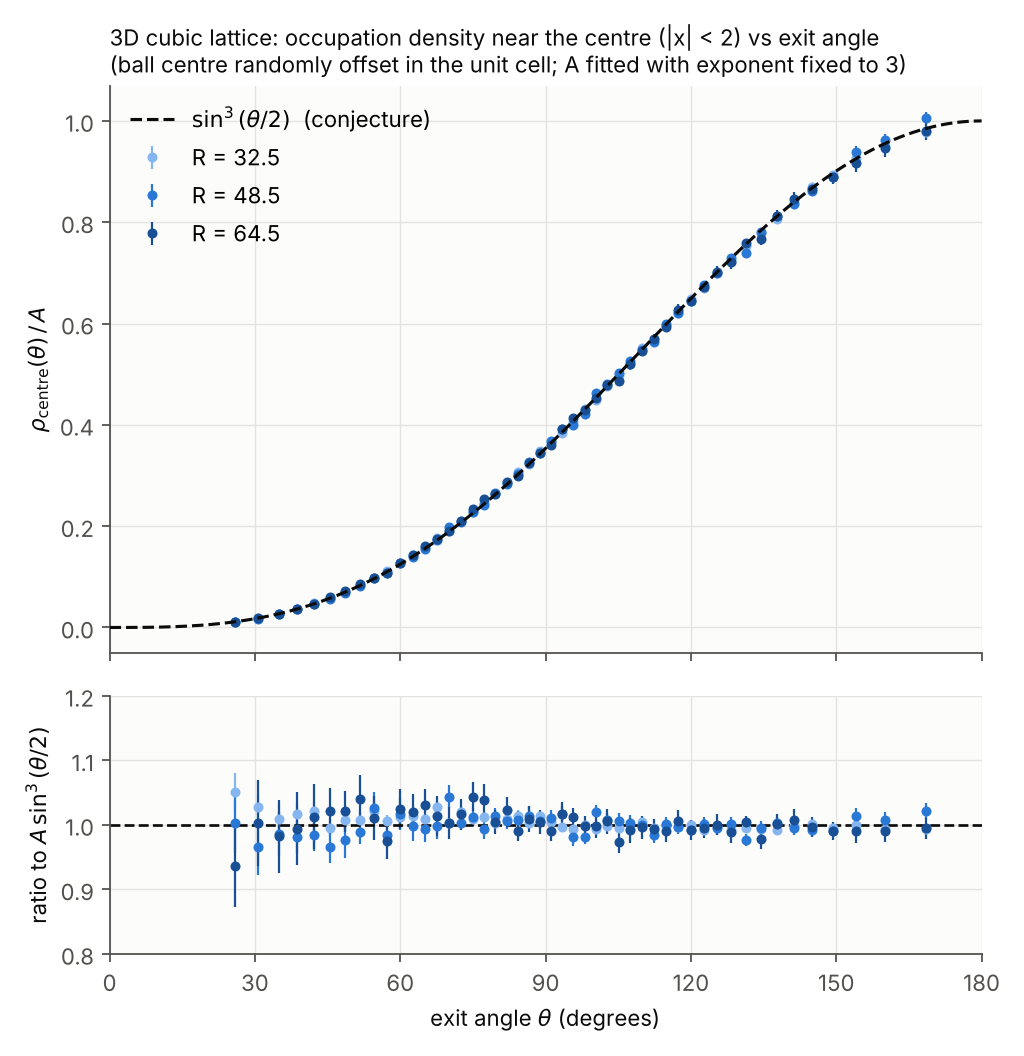}
\caption{3D SAW: occupation density near the centre ($|x-c|<2$) divided by the fitted amplitude
(exponent fixed to $3$) as a function of the exit angle, for $R=32.5$, $48.5$, $64.5$ with random lattice
embedding; dashed line: $\sin^3(\theta/2)$. Bottom: ratio to $A\sin^3(\theta/2)$. The first two angular
bins are excluded from the fits.}
\label{fig:shape}
\end{figure}

For each $R$ and $r$, the occupation density near the centre is fitted to $A\,\sin^p(\theta/2)$ averaged
over each angular bin, and $p$ is extrapolated to $r\to0$ (Appendix~\ref{app:num-analysis}). We also fit
the exponent $p_{\rm small}$ of the small-angle region ($\theta<66^\circ$ in $d=3$) and a deformation
parameter $\lambda$ in $A\,\sin^d(\theta/2)\,[1+\lambda\cos^2(\theta/2)]$ (conjecture: $\lambda=0$). Table~\ref{tab:centre}
and Figure~\ref{fig:shape} give the results.

\begin{table}[!htb]
\centering
\small
\begin{tabular}{@{}lllllll@{}}
\toprule
system & embedding & $R$ & $p$ & $p_{\rm small}$ & $\lambda$ & expected\\
\midrule
2D SAW & fixed & 32.5 & $1.995(2)$ & $1.968(6)$ & $0.007(3)$ & \\
       &       & 64.5 & $1.989(6)$ & $2.004(12)$ & $0.011(6)$ & \\
       &       & 128.5 & $2.010(16)$ & $2.005(30)$ & $-0.013(17)$ & \\
       & \multicolumn{2}{l}{combined} & $1.995(3)$ & & & $2$ (exact)\\
\midrule
3D SAW & fixed & 32.5 & $3.000(9)$ & $3.009(19)$ & $0.013(8)$ & \\
       &       & 48.5 & $3.021(13)$ & $2.909(33)$ & $-0.005(11)$ & \\
       &       & 64.5 & $2.957(27)$ & $3.054(59)$ & $0.035(26)$ & \\
       & random & 32.5 & $2.988(9)$ & $2.983(16)$ & $0.024(8)$ & \\
       &       & 48.5 & $3.013(21)$ & $3.033(38)$ & $0.004(18)$ & \\
       &       & 64.5 & $2.973(35)$ & $3.055(60)$ & $0.029(31)$ & \\
       & \multicolumn{2}{l}{combined} & $2.998(9)$ & $2.992(20)$ & $0.004(11)^{\,a}$ & $3$ (conj.)\\
\midrule
3D RW  & random & 32.5 & $3.001(6)$ & $3.016(14)$ & $0.013(6)$ & \\
       &        & 48.5 & $3.003(9)$ & $3.031(26)$ & $0.004(9)$ & \\
       & \multicolumn{2}{l}{combined} & $3.002(6)$ & & & $3$ (exact)\\
\midrule
4D SAW & fixed & 18.5 & $4.006(7)$ & $4.11(4)$ & $0.069(8)$ & \\
       &       & 24.5 & $3.993(17)$ & $4.12(7)$ & $0.044(16)$ & $4$ (mean field)\\
\midrule
\multicolumn{7}{@{}l}{3D SAW/RW ratio: slope of $\log(\rho_{\rm SAW}/\rho_{\rm RW})$ against $\log\sin(\theta/2)$:\quad
$\delta p=-0.010(11)$\quad (expected $0$)}\\
\bottomrule
\end{tabular}
\caption{Exponent $p$ of the angular law $\rho\propto\sin^p(\theta/2)$ of the occupation density near
the centre ($r\to0$ extrapolation), small-angle exponent $p_{\rm small}$, and deformation parameter $\lambda$.
`Random' embedding: centre of the ball at a random point of the unit cell. At $R=24.5$ the 3D data are
still distorted ($p=2.948(5)$, $\lambda=0.073(4)$) and are not used. $^a$: runs with $R\geq48.5$. In $d=4$, finite-size
and logarithmic corrections are visible in $p_{\rm small}$ and $\lambda$ at these small sizes. The fixed-embedding
runs used a first version of the sampler, which differs only in the first angular bin, excluded from all
fits (Appendix~\ref{app:num-ensemble}).}
\label{tab:centre}
\end{table}

In $d=3$ the combined exponent is $p=2.998\pm0.009$, the small-angle exponent $2.992\pm0.020$ (the OPE
prediction \eqref{eq:small-angle}), and $\lambda$ vanishes within $0.011$; the shape agrees with
$\sin^3(\theta/2)$ to about $2\%$ for $R\geq48.5$. Local exponents in the angular windows $23$--$61^\circ$,
$61$--$106^\circ$, $106$--$180^\circ$ are $2.987(23)$, $2.952(15)$, $3.010(30)$. The $1.5\%$ deficit at mid-angles
also appears for the random walk, whose exact law is $\sin^3(\theta/2)$, and is thus a systematic effect of
the method at these sizes. It cancels in the ratio of SAW and random-walk densities, obtained with identical
geometry, binning and analysis: this ratio is a pure power of $\sin(\theta/2)$ ($\chi^2/\mathrm{dof}\leq1$),
with exponent $\delta p=-0.010\pm0.011$ and window exponents $-0.033(30)$, $-0.004(24)$, $+0.016(44)$. The 2D
control gives $1.995(3)$ (exact value $2$), and $d=4$ gives $4$ within $0.01$.

The amplitude of the centre density scales as $R^{-\Db}$: effective exponents between successive sizes are
$0.666(5)$ and $0.663(15)$ in $d=2$ (exact $2/3$), $1.27(3)$ to $1.40(10)$ in $d=3$ (expected $1.298$;
$1.282(24)$ from $R=32.5$ to $64.5$ with random embedding), and $0.986(14)$ for the 3D random walk (exact $1$).
The exit density gives the boundary exponent $2\hd$: $1.214\to1.248\to1.253(2)$ for $R=32.5\to128.5$ in
$d=2$ (exact $5/4$), and $2.653$--$2.660$ in $d=3$, to be compared with $2\hd=1+\eta_\parallel=2.664$ from the
surface exponent $\gamma_{11}$ of \cite{Grassberger05}.

\subsection{Off-centre points: test of conformal invariance}
\label{sec:num-covariance}

\begin{figure}[!htb]
\centering
\includegraphics[width=\textwidth]{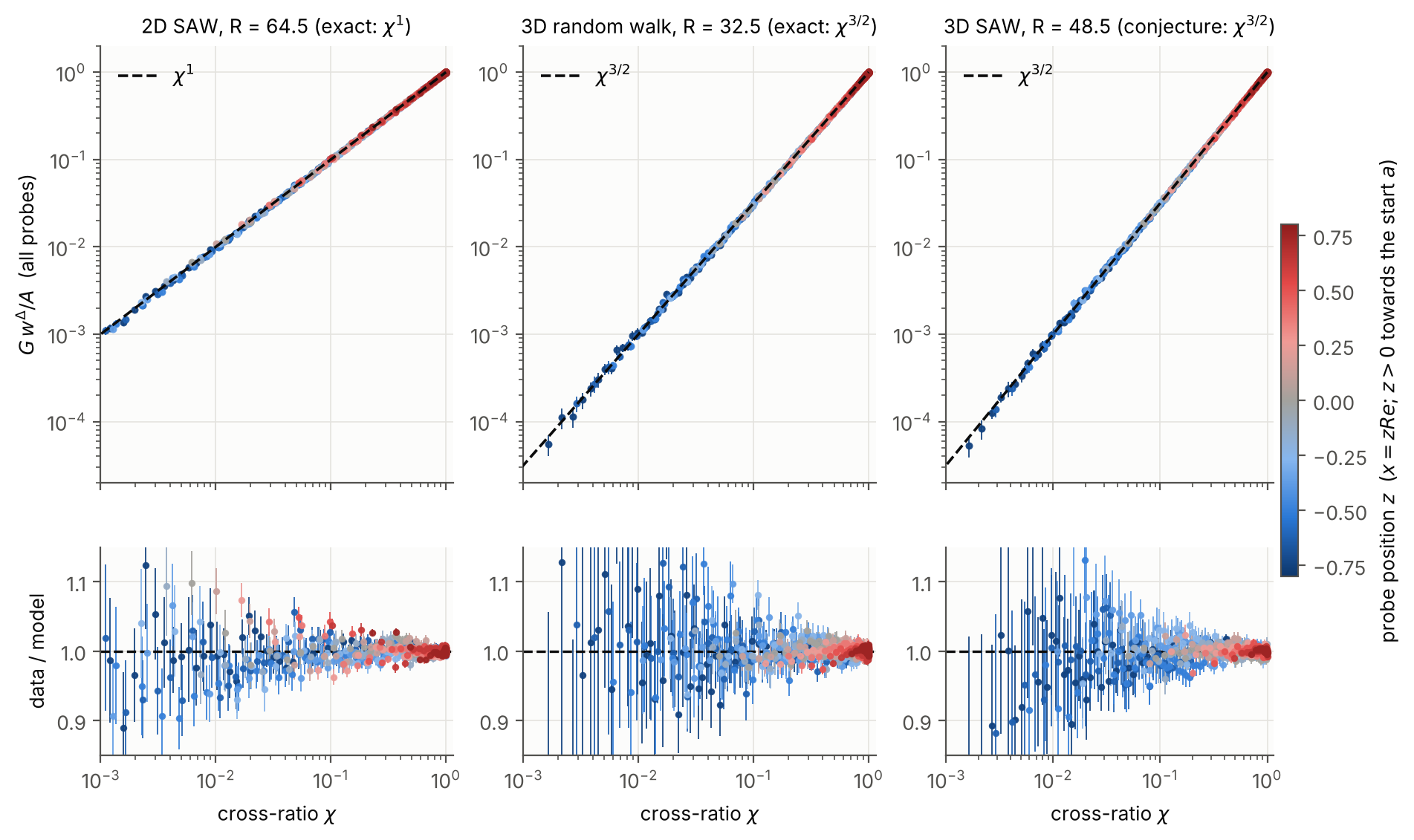}
\caption{Collapse test on the symmetry axis. Top: probe densities times $w^\Delta/A$ against the
cross-ratio $\chi$ for the 13 probes (colour: position $z$ along the axis; red towards the start point
$a$), with the fitted $\Delta$, $A$, $\delta$; dashed: $\chi^{d/2}$. Bottom: data divided by the fitted
model. Left: 2D SAW (exact $\chi$); middle: 3D random walk (exact $\chi^{3/2}$); right: 3D SAW, $R=48.5$
(conjecture $\chi^{3/2}$).}
\label{fig:axis}
\end{figure}

\begin{figure}[!htb]
\centering
\includegraphics[width=\textwidth]{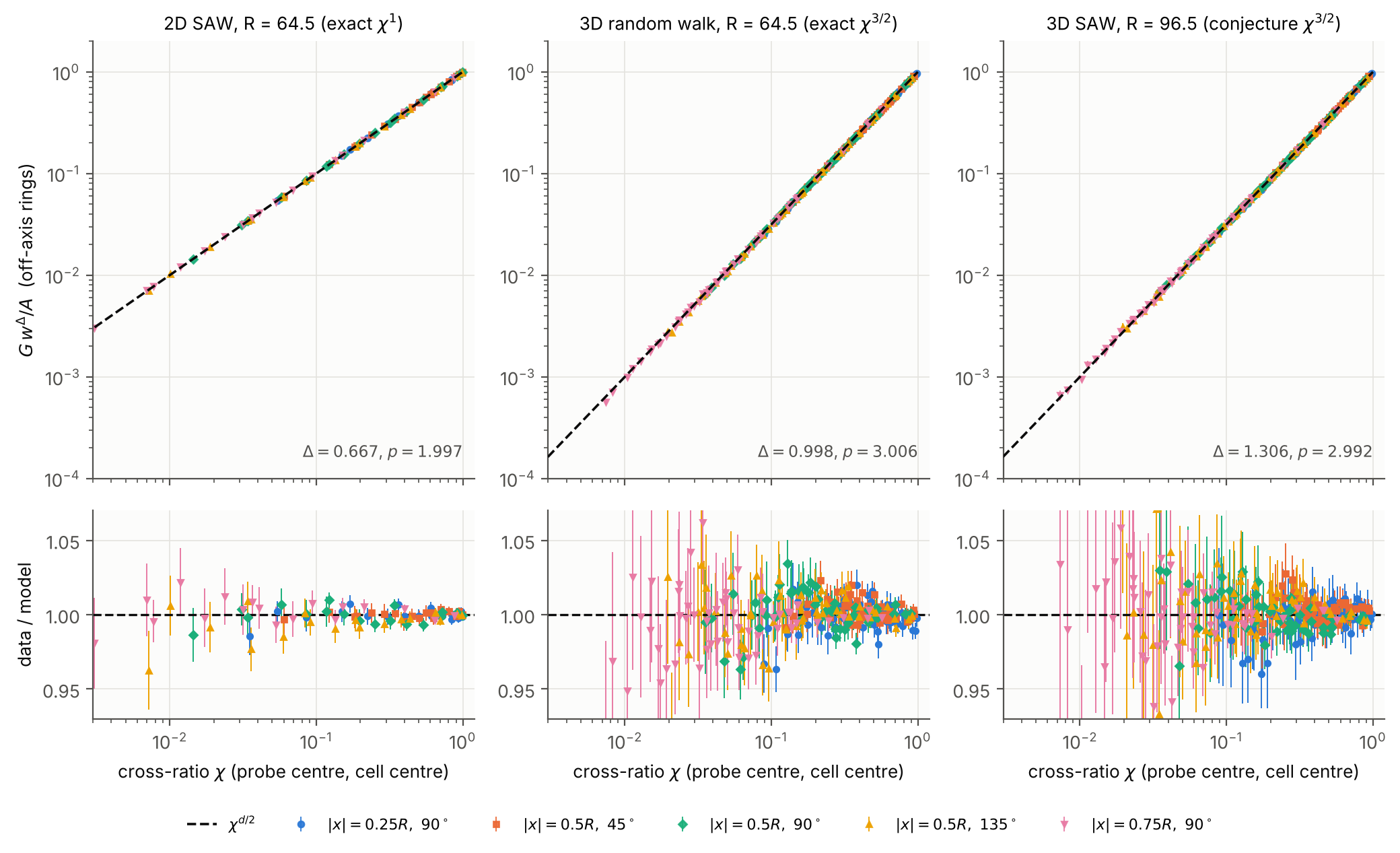}
\caption{Collapse test off the axis: densities of the five rings of probes, as in
Fig.~\ref{fig:axis}. Left: 2D SAW, $R=64.5$; middle: 3D random walk, $R=64.5$; right: 3D SAW, $R=96.5$.}
\label{fig:offaxis}
\end{figure}

Conjecture~\ref{conj:covariant} predicts the density in every probe ball. With lattice positions
measured from $c$ and divided by $R+\delta$, the probe densities are fitted to
\begin{equation}
\rho_j(t)\simeq A\,\Big\la w(x)^{-\Delta}\,\chi_\B(x;a,b)^{p/2}\Big\ra_{x\in B_j,\ b\in{\rm bin}\ t},
\label{eq:probe-model}
\end{equation}
averaged over the probe ball $B_j$ and the exit bin $t$, with $A$, $\Delta$, $p$, $\delta$ free. The covariant
form holds if the fit is good with $p=d$ and $\Delta=\Db$. Configurations $(x,\theta)$ with the same value
of $\chi_\B$ test conformal covariance (at fixed $\chi$, the density depends on $x$ only through
$w(x)^{-\Db}$), and the dependence on $\chi$ tests the single power $F\propto\chi^{d/2}$. The shift
$\delta$ is an effective-radius correction (an extrapolation length of order one lattice spacing): it
changes $w$ and $\chi_\B$ at order $\delta/R$ off the centre, but not at the centre, where
$\chi_\B=\sin^2(\theta/2)$. Without $\delta$, the exponents of individual probes drift from $2.93$ to $3.29$
across the axis at $R=32.5$ ($\chi^2/\mathrm{dof}=5.7$). The random walk shows the same drift, both in the
simulation and in the exact lattice Green function, whose continuum limit is exactly covariant: it is a
lattice-boundary effect, removed by one value of $\delta$ per run ($\delta\approx0.4$--$0.6$ for the SAW,
$0.3$--$0.4$ for the random walk). Table~\ref{tab:covariance} and Figures~\ref{fig:axis}--\ref{fig:offaxis}
give the results.

\begin{table}[!htb]
\centering
\begin{tabular}{@{}llllll@{}}
\toprule
system & $R$ & probes & $\Delta$ & $p$ & $\delta$\\
\midrule
3D SAW & 32.5 & axis & $1.345(2)$ & $3.002(2)$ & $0.44(1)$\\
       &      & rings & $1.319(2)$ & $2.997(2)$ & $0.44(1)$\\
       & 48.5 & axis & $1.321(3)$ & $2.999(4)$ & $0.45(2)$\\
       &      & rings & $1.310(3)$ & $2.995(3)$ & $0.50(3)$\\
       & 64.5 & axis & $1.313(6)$ & $3.004(8)$ & $0.53(5)$\\
       &      & rings & $1.310(3)$ & $2.998(4)$ & $0.57(5)$\\
       & 96.5 & axis & $1.302(17)$ & $3.033(16)$ & $1.0(3)$\\
       &      & rings & $1.306(9)$ & $2.992(13)$ & $0.5(2)$\\
       & \multicolumn{2}{l}{expected} & $1.298$ & $3$ & \\
\midrule
3D RW & 64.5 & axis & $1.004(7)$ & $3.004(7)$ & $0.32(6)$\\
      &      & rings & $0.998(4)$ & $3.006(4)$ & $0.42(5)$\\
      & \multicolumn{2}{l}{exact} & $1$ & $3$ & \\
2D SAW & 64.5 & axis & $0.664(2)$ & $2.000(2)$ & $0.26(3)$\\
       &      & rings & $0.667(2)$ & $1.997(4)$ & $0.23(5)$\\
       & \multicolumn{2}{l}{exact} & $2/3$ & $2$ & \\
\bottomrule
\end{tabular}
\caption{Fits of the covariant form \eqref{eq:probe-model} to the probe densities (13 probes on the
axis; five rings of probes off the axis, $270$ data per run), with $A$, $\Delta$, $p$, $\delta$ free.
$\chi^2/\mathrm{dof}$ (which ignores correlations between bins) is $0.4$--$0.8$ for the 3D fits with $R\geq48.5$ and
the controls ($1.6$ for the 2D axis fit), and $2.4$ at $R=32.5$, where the errors are smallest (residuals of $1$--$2\%$). Restricting the axis probes to $|z|\leq0.5$ gives
$\Delta=1.317(7)$, $1.313(12)$, $1.305(19)$ at $R=32.5$, $48.5$, $64.5$, closer to $1.298$; the excess
of $\Delta$ comes from the probes nearest to the boundary and decreases with $R$.}
\label{tab:covariance}
\end{table}

On and off the axis, all probe densities of the 3D SAW collapse onto a single function
$A\,w^{-\Delta}\chi^{p/2}$ over $10^{-3}\lesssim\chi\leq1$ (Figs.~\ref{fig:axis}--\ref{fig:offaxis}). The
off-axis configurations, which depend on the polar angle of the exit point and on its azimuth relative to
the probe, test covariance beyond the two-parameter family of the axis. The fitted $p$ is $3$ within $0.008$
in all ring fits and in the axis fits up to $R=64.5$; at $R=96.5$ the axis fit gives $3.033(16)$ ($2\sigma$)
and the more precise ring fit $2.992(13)$. The bulk exponent $\Delta$, obtained at a single size from the
dependence on $w$, decreases with $R$ towards $\Db=1.298$ and agrees with it at $R=96.5$. The controls
reproduce their exact values, and at $R=64.5$ the SAW and random-walk exponents $p$ differ by $-0.008(6)$
(rings) and $0.000(11)$ (axis). These results support the conformal invariance of the 3D SAW.

\subsection{Boundary points: dimension of the boundary operator}
\label{sec:num-boundary}

\begin{figure}[!htb]
\centering
\includegraphics[width=\textwidth]{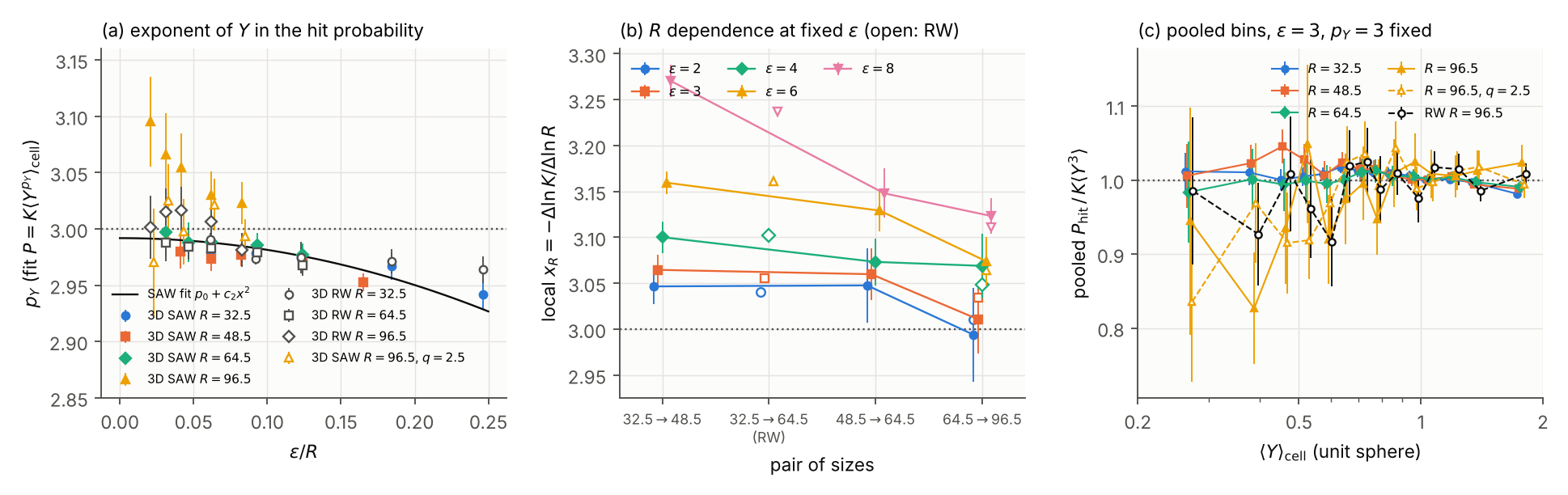}
\caption{Boundary hitting probabilities. (a) Exponent $p_Y$ against $\varepsilon/R$ for the 3D SAW
(filled) and the 3D random walk (open); line: fit $p_0+c_2(\varepsilon/R)^2$ to the SAW values,
$p_0=2.992(5)$. (b) Local size exponent $x_R$ at fixed $\varepsilon$ between successive sizes. (c) Pooled hit
probability divided by $K_\varepsilon\la Y^3\ra_{\rm cell}$ against $Y$, $\varepsilon=3$.}
\label{fig:bdry}
\end{figure}

By Conjecture~\ref{conj:boundary}, the probability that the walk comes within $\varepsilon$ of a boundary
point $x_b$ is $K_\varepsilon R^{-x_R}Y^{p_Y}$ with $p_Y=x_R=3$. For each $\varepsilon$, the hitting probabilities,
averaged over cells of $(a,b,x_b)$ configurations and pooled into bins of $Y$, are fitted to
$K_\varepsilon\la Y^{p_Y}\ra_{\rm cell}$, the average of $Y^{p_Y}$ over each cell (Appendix~\ref{app:num-analysis}). Table~\ref{tab:boundary} and Figure~\ref{fig:bdry} give the results.

\begin{table}[!htb]
\centering
\begin{tabular}{@{}lllllll@{}}
\toprule
 & $R$ & $\varepsilon=2$ & $\varepsilon=3$ & $\varepsilon=4$ & $\varepsilon=6$ & $\varepsilon=8$\\
\midrule
3D SAW & 32.5 & $2.979(9)$ & $2.978(8)$ & $2.974(10)$ & $2.967(12)$ & $2.942(14)$\\
       & 48.5 & $2.980(15)$ & $2.973(11)$ & $2.977(10)$ & $2.970(8)$ & $2.953(8)$\\
       & 64.5 & $2.997(22)$ & $2.988(17)$ & $2.988(12)$ & $2.985(11)$ & $2.977(10)$\\
       & 96.5 & $3.095(40)$ & $3.066(37)$ & $3.054(30)$ & $3.030(21)$ & $3.023(19)$\\
       & 96.5$^{a}$ & $2.970(48)$ & $3.025(33)$ & $2.998(29)$ & $3.022(23)$ & $2.993(15)$\\
\midrule
3D RW  & 32.5 & $2.990(6)$ & $2.973(5)$ & $2.975(14)$ & $2.971(11)$ & $2.964(12)$\\
       & 64.5 & $2.987(16)$ & $2.984(12)$ & $2.983(10)$ & $2.979(8)$ & $2.968(9)$\\
       & 96.5 & $3.001(28)$ & $3.015(20)$ & $3.016(21)$ & $3.007(14)$ & $2.981(15)$\\
       & 96.5$^{b}$ & $3.001$ & -- & $3.000$ & -- & --\\
\midrule
2D SAW & 64.5 & $1.976(8)$ & $1.992(8)$ & $1.991(8)$ & $1.985(8)$ & $1.986(10)$\\
       & 128.5 & $1.992(40)$ & $2.008(27)$ & $2.038(28)$ & $2.017(17)$ & $2.012(13)$\\
\bottomrule
\end{tabular}
\caption{Exponent $p_Y$ of $Y$ in the probability to visit the $\varepsilon$-neighbourhood of a boundary
point (expected: $3$ in $d=3$, $2$ in $d=2$). $^a$: independent run with a different importance
function (parameter $q=2.5$ instead of $2$, Appendix~\ref{app:num-sampler}). $^b$: exact lattice random walk (Green
functions, no statistical error), mean over single boundary points.}
\label{tab:boundary}
\end{table}

\begin{itemize}
\item \emph{Exponent of $Y$.} For $\varepsilon\leq4$, $p_Y$ lies between $2.97$ and $3.03$ at all sizes,
except at $R=96.5$ with the first importance function ($3.05$--$3.10$, i.e.\ $1$--$2.4\sigma$ above $3$);
the independent run at the same size gives $2.97$--$3.03$. A fit $p_0+c_2(\varepsilon/R)^2$ to all SAW values
gives $p_0=2.992(5)$ ($3.015(15)$ with an additional linear term); the same fits give $2.986(3)$ and
$3.016(12)$ for the random walk (exact value $3$). At every $(R,\varepsilon)$ the SAW and random-walk values
agree within errors, and the exact lattice random walk gives $p_Y=3.000$ at $R=96.5$.
\item \emph{Size exponent.} At fixed $\varepsilon$, the local exponents $x_R$ decrease towards $3$ as $R$
grows, from $3.05$--$3.27$ ($R=32.5\to48.5$) to $2.99$--$3.12$ ($64.5\to96.5$), with the same values
for the random walk (Fig.~\ref{fig:bdry}b). The finite-size correction cancels in the ratio of the SAW
and random-walk amplitudes: a joint fit gives $x_R({\rm SAW})-x_R({\rm RW})=-0.004(5)$. Since
$x_R({\rm RW})=3$ exactly, $x_R=3$ to $0.5\%$ for the 3D SAW.
\item \emph{Two-dimensional amplitude.} The 2D hitting probabilities reproduce the exact restriction law
$\frac58(\varepsilon Y)^2$, with an effective radius equal to the lattice radius within $1$--$5\%$
($0.984$--$1.051$ at $R=64.5$ for $\varepsilon=2$--$8$, $0.96$--$1.01$ at $R=128.5$ and $256.5$).
\item \emph{Near-wall profile.} Fitting the density at depth $\geq3$ lattice spacings to the covariant
form, with the wall shift free, gives the angular exponent $p=3.004(5)$, as required by a boundary operator
of dimension $3$. The profile exponent $p-\Delta=\dF$ comes out as $1.676(11)$ for $R\leq64.5$ and $1.695(9)$
including $R=96.5$, to be compared with $1/\nu=1.7018$ (the same procedure gives $2.01(2)$ for the random
walk, exact $2$, and $1.32(2)$ in $d=2$, exact $4/3$). Since it depends on the fitted wall shift, we regard
this exponent as consistent with $1/\nu$ but not precisely determined.
\end{itemize}

\subsection{Assessment}
\label{sec:num-assessment}

The numerical results support the three conjectures of Section~\ref{sec:ope} in $d=3$:
\begin{enumerate}
\item the angular law at the centre is $|\sin(\theta/2)|^p$ with $p=3.00\pm0.01$, small-angle exponent
$2.99\pm0.02$, no deformation within $1\%$, and a SAW/random-walk ratio which is constant within
$1\%$ in the exponent (Conjecture~\ref{conj:centre});
\item conformal invariance holds on and off the axis: the probe densities collapse onto
$w^{-\Delta}\chi^{p/2}$ with $p=3$ within $0.01$ in all fits but one ($3.033(16)$, axis, $R=96.5$) and
$\Delta\to1.30$, once one effective-radius shift per run is fitted (Conjecture~\ref{conj:covariant});
\item boundary visits carry the dimension $3$ of the stress tensor: $p_Y$ and $x_R$ equal their exact
random-walk values within $0.5\%$, and the near-wall angular exponent is $3.004(5)$
(Conjecture~\ref{conj:boundary} and the boundary OPEs).
\end{enumerate}
The main limitations are the moderate sizes ($R\leq96.5$), the fitted effective-radius shift off the
centre, the identification of occupation densities with visiting probabilities, and an uncertainty of
about $25\%$ on the error inflation factor. Deviations $|p-3|$ of a few $10^{-3}$ are not excluded; the
systematic errors of the method at these sizes are of the same order, as the random-walk control shows.

%%%% ---- sec5_conclusion.tex ----
%======================================================================
\section{Conclusion and open questions}
\label{sec:conclusion}
%======================================================================

We have described a dictionary between the restriction property of self-avoiding walks and
statistical field theory, valid in any dimension: conditioning fields $\Phi_A$, the non-linear
fundamental relation \eqref{eq:fundamental}, the pinching field $\Phib$ of dimension $d-\dF$, and the
identification \eqref{eq:boundary-restriction} of the conditioning field of infinitesimal boundary sets
with the normal--normal component of the stress tensor. Its main consequences are the two boundary
OPEs \eqref{eq:ope-pinching} and \eqref{eq:ope-psipsi}, in which the stress tensor is the leading
non-trivial boundary field (and, for the pinching field, the identity is absent). Combined with a
simplicity assumption, they lead to
Conjectures~\ref{conj:centre}--\ref{conj:boundary}: the visiting probability of a small ball at the
centre of the unit ball is $C\,r^{\Db}|\sin(\theta/2)|^d$; conformal covariance extends this to the
single-power form $w^{-\Db}\chi^{d/2}$ at every point; and small boundary sets are visited with
probability $K_K\,(\varepsilon Y)^d$. Monte Carlo simulations on the cubic lattice support the three
statements, at the level of $1\%$ for the exponents, with a random-walk control processed identically.

Several questions remain open.
\begin{enumerate}
\item \emph{Why the single power?} The small-angle behaviour $\theta^d$ follows from the boundary OPE,
but the absence of corrections at larger angles, $F(\chi)=C\chi^{d/2}$, is an assumption. In $d=2$ it can
be derived from the level-two null vector of $\Psid$ and regularity at $\chi=1$, and, conversely, the
single-power property together with Virasoro symmetry and the restriction inputs $c=0$, $h_T=2$
selects the SAW dimensions (Section~\ref{sec:ope-boundary}). In $d=3$ there is no Virasoro algebra, and the
boundary blocks \eqref{eq:bdry-blocks} do not depend on $\Db$. One would like a mechanism, presumably
based on restriction applied to bulk sets (Section~\ref{sec:pinching}), that plays the role of the null
vector. A bootstrap formulation using the regularity of the correlation function at $\chi=1$ and the
positivity of probabilities \cite{He-notes,He26} is a possible route.
\item \emph{Structure of the boundary theory.} If Conjecture~\ref{conj:covariant} holds, the boundary
data seen by $\Phib$ in $\la\Psid\Phib\Psid\ra$ coincide, up to normalisation, with those of a free field,
eq.~\eqref{eq:Ak}, although the bulk dimension $\Db$ is not the free one. The boundary values of the
stress tensor define fields of dimension $3$ on the two-dimensional boundary. Do their correlation
functions form a two-dimensional CFT, and does that theory have its own stress tensor?
\item \emph{Other correlation functions.} The ensemble of SAW loops through two points gives access
to bulk two-point functions $\la\Phib\Phib\ra$ in a domain with a boundary. There the bulk channel contains the
identity (small loops), $\Phib$ and the irrelevant four-leg field $\Phibb$, while the boundary channel starts with
$\Tnn$ and has no identity. Crossing symmetry with these inputs, supplemented by positivity, may
constrain $\Db$ itself.
\item \emph{Further numerical tests.} Conjecture~\ref{conj:boundary} and \eqref{eq:ope-psipsi} predict that the
boundary two-leg exponent of the 3D SAW is exactly $3$, which could be measured directly, for instance
through self-avoiding polygons attached to a wall. Larger balls ($R\geq128$) would sharpen the
off-centre tests, remove the need for the effective-radius shift, and settle the near-wall profile
exponent. The universality of the boundary amplitudes $K_K$ is also open: in $d=2$, $K_K=\hd\,\hcap(K)$, so
that their ratios for different shapes depend only on the geometry.
\end{enumerate}

\paragraph{Acknowledgements and generative AI statement.} The theoretical framework of
Sections~\ref{sec:restriction} and \ref{sec:ope} and its consequences were first developed in 2017, in the
unpublished notes \cite{Bernard-notes}. They were extended in collaboration with Yifei He
\cite{He-notes,He26,Bernard-Agay}, in particular the
two-dimensional single-power analysis (end of Section~\ref{sec:ope-boundary}) and the bootstrap
considerations of Sections~\ref{sec:covariance} and \ref{sec:conclusion}. We thank her, and Jesper
Jacobsen, for many discussions. Numerical simulation is not the author's field of expertise: all
simulations and their analysis were carried out with the assistance of Claude Opus 5.5 (Anthropic), and
the codes are available from the author. Claude Opus 5.5 was also used to help write the manuscript. All
theoretical results were checked by the author, who takes full responsibility for the content. The author
is partly supported by the CNRS, the ENS and the Simons Foundation through the Simons Collaboration on
Probabilistic Paths to Quantum Field Theory.

\appendix
%%%% ---- appE_conformal.tex ----
%======================================================================
\section{\texorpdfstring{Basics of conformal transformations in dimension $d$}{Basics of conformal transformations in dimension d}}
\label{app:conformal}
%======================================================================

\paragraph{The conformal group.} For $d\geq3$, conformal transformations of $\R^d\cup\{\infty\}$ are
compositions of translations, rotations, dilatations and special conformal transformations (Liouville's
theorem). A special conformal transformation is a translation conjugated by the inversion
$x\mapsto x/x^2$: $x'/x'^2=x/x^2-b$, i.e.
\begin{equation}
x'=\frac{x-x^2\,b}{1-2\,x\cdot b+x^2b^2}.
\end{equation}
The group is isomorphic to $SO(d+1,1)$. A conformal map $f$ has a local scale factor $\Omega(x)=|f'(x)|$,
and the key identity is
\begin{equation}
|f(x)-f(y)|^2=\Omega(x)\,\Omega(y)\,|x-y|^2 .
\label{eq:mobius-distance}
\end{equation}
It implies that $Y=|a-b|/(|x-a||x-b|)$ transforms as $Y\mapsto Y/\Omega(x)$, so that $\varepsilon Y$ is invariant
when $\varepsilon$ is a length at $x$.

\paragraph{From the half-space to the ball.} Let $e$ be the unit normal to $\partial\Hh_d$, $\Hh_d=\{X:X\cdot e>0\}$.
The map
\begin{equation}
\psi(X)=-e+\frac{2\,(X+e)}{|X+e|^2}
\label{eq:psi}
\end{equation}
(the inversion in the sphere of radius $\sqrt2$ centred at $-e$) maps $\Hh_d$ onto the unit
ball $\B$, $\partial\Hh_d$ onto $\partial\B$, $0$ to $e$ and $\infty$ to $-e$; indeed, if $X\cdot e=0$ then
$e\cdot(X+e)=1$ and $|\psi(X)|^2=1-4/|X+e|^2+4/|X+e|^2=1$. Its scale factor is $|\psi'(X)|=2/|X+e|^2$, and
$w(\psi X)=\frac12(1-|\psi X|^2)=|\psi'(X)|\,(X\cdot e)$: the function $w$ of \eqref{eq:chiB} is the conformal
factor that replaces the distance to the boundary. Conversely, an inversion centred at a boundary point of a
ball maps the ball onto a half-space; on the boundary sphere it reduces to a stereographic projection.

\paragraph{Embedding formalism.} Points of $\R^d$ are identified with null rays of $\R^{d+1,1}$:
\begin{equation*}
x\mapsto P_x=(P^+,P^-,P^\mu)=(1,x^2,x^\mu),\qquad P\cdot Q=-\tfrac12(P^+Q^-+P^-Q^+)+P^\mu Q^\mu,
\end{equation*}
so that $-2P_x\cdot P_y=(x-y)^2$. $SO(d+1,1)$ acts linearly, and a scalar field of dimension $\Delta$ is a homogeneous
function of degree $-\Delta$ of $P$. Invariants are ratios of scalar products in which the rescalings $P\to\lambda P$
cancel: with four points, the six products $P_i\cdot P_j$ modulo four rescalings leave two cross-ratios,
\begin{equation}
u=\frac{x_{12}^2x_{34}^2}{x_{13}^2x_{24}^2},\qquad v=\frac{x_{14}^2x_{23}^2}{x_{13}^2x_{24}^2}.
\end{equation}

\paragraph{Boundary conformal transformations.} The transformations that preserve the half-space are those
of $SO(d+1,1)$ that fix the vector $V=(0,0,e)$, since $P_x\cdot V=x\cdot e=y$; they form a group $SO(d,1)$,
which acts on the boundary $\R^{d-1}$ as its conformal group. Invariants now also involve $P\cdot V$. For one
bulk point $X$ and two boundary points $A$, $B$ ($P_A\cdot V=P_B\cdot V=0$), the four products $P_X\cdot P_A$,
$P_X\cdot P_B$, $P_A\cdot P_B$, $P_X\cdot V$ modulo three rescalings leave a single invariant,
\begin{equation}
\chi_{\Hh}^{-1}=\frac{(-2P_X\cdot P_A)(-2P_X\cdot P_B)}{(P_X\cdot V)^2\,(-2P_A\cdot P_B)}=\frac{|X-A|^2\,|X-B|^2}{y^2\,|A-B|^2},
\label{eq:chiHinv}
\end{equation}
with $y=X\cdot e$. Mapping $A\to0$ and $B\to\infty$ gives $\chi_{\Hh}=y^2/|X|^2\in(0,1]$, with $\chi_{\Hh}=1$ on the
half-line above $A$ (the geodesic from $A$ to $B$). For two bulk points the invariant is
$\xi=(-2P_{x_1}\cdot P_{x_2})/(4(P_{x_1}\cdot V)(P_{x_2}\cdot V))=(x_1-x_2)^2/(4y_1y_2)$. Boundary three-point functions
of boundary scalars take the standard form; in particular, for a boundary field $\mathcal O$ of dimension $h$ at
$x_b\in\partial\Hh_d$,
\begin{equation}
\frac{\la\Psid(A)\,\mathcal O(x_b)\,\Psid(B)\ra_{\Hh_d}}{\la\Psid(A)\Psid(B)\ra_{\Hh_d}}\propto\Big(\frac{|A-B|}{|x_b-A|\,|x_b-B|}\Big)^{h}=Y^h .
\end{equation}
By \eqref{eq:psi} and \eqref{eq:mobius-distance}, all these formulas carry over to the unit ball with $y$ replaced
by $w(x)$; the ball cross-ratio is \eqref{eq:chiB}.

\paragraph{From the half-space to the ball: correlation functions.} Consider boundary fields
$\Psid$ of dimension $\hd$ at $A,B\in\partial\Hh_d$ and a bulk scalar $\Phib$ of dimension $\Db$ at
$X\in\Hh_d$, at distance $y=X\cdot e$ from the boundary. The normalised correlation function has weight
$0$ at $A$ and $B$ and weight $\Db$ at $X$. The factor $y^{-\Db}$ carries the weight at $X$, and the
remainder is invariant, hence a function of the single invariant $\chi_{\Hh}(X;A,B)$ of \eqref{eq:chiHinv}:
\begin{equation}
\frac{\la\Psid(A)\,\Phib(X)\,\Psid(B)\ra_{\Hh_d}}{\la\Psid(A)\,\Psid(B)\ra_{\Hh_d}}=y^{-\Db}\,F\big(\chi_{\Hh}(X;A,B)\big).
\label{eq:chiH}
\end{equation}
Under the map $\psi$ of \eqref{eq:psi}, the identity \eqref{eq:mobius-distance} gives
$\chi_{\Hh}(X;A,B)=\chi_\B(\psi X;\psi A,\psi B)$, and $w(\psi X)=|\psi'(X)|\,y$. The fields transform as
\begin{equation*}
\la\Psid(\psi A)\,\Phib(\psi X)\,\Psid(\psi B)\ra_\B=|\psi'(A)|^{-\hd}\,|\psi'(X)|^{-\Db}\,|\psi'(B)|^{-\hd}\,
\la\Psid(A)\,\Phib(X)\,\Psid(B)\ra_{\Hh_d},
\end{equation*}
and similarly for the two-point function. The boundary factors cancel in the ratio, and
\begin{equation*}
G_\B(\psi X;\psi A,\psi B)=|\psi'(X)|^{-\Db}\,y^{-\Db}\,F(\chi_{\Hh})=w(\psi X)^{-\Db}\,F\big(\chi_\B(\psi X;\psi A,\psi B)\big),
\end{equation*}
which is \eqref{eq:GB}, with the same function $F$ in the half-space and in the ball.

%%%% ---- appF_numerics.tex ----
%======================================================================
\section{Numerical methods}
\label{app:numerics}
%======================================================================

\subsection{Lattice ensemble}
\label{app:num-ensemble}

\emph{Ball.} $D_R=\{x\in\Z^d:|x-c|<R\}$ with $R$ half-integer. In the fixed embedding $c=0$, and no lattice
site lies on the sphere. In the random embedding $c$ is drawn uniformly in the unit cell $[0,1)^d$ for each
batch; this averages over the orientation of the lattice relative to the sphere and removes most
discreteness effects ($\chi^2/\mathrm{dof}$ of the centre fits drops from $1.5$--$4.7$ to $0.6$--$1.6$ at
$R=32.5$).

\emph{Start site.} Let $(0,\dots,0,z_{\rm top})$ be the highest site of the lattice column through the
origin that lies in $D_R$. The start site is the next site of the column, $a=(0,\dots,0,z_{\rm top}+1)$, just
outside $D_R$. Its horizontal distance to the vertical through $c$ is $|(c_1,\dots,c_{d-1})|<\sqrt{d-1}$
lattice spacings (zero in the fixed embedding), and polar angles are measured from $e=(a-c)/|a-c|$.

\emph{Ensemble.} The sampled walks are $\gamma=(\gamma_0=a,\gamma_1,\dots,\gamma_n)$ with first step
$\gamma_1=a-e_d$ ($e_d$ the unit vector of the last lattice axis), distinct $\gamma_1,\dots,\gamma_{n-1}\in D_R$,
and $\gamma_n\notin D_R$, $\gamma_n\neq a$, weighted by $z_c^n$. Conditioned on $\gamma_n=b$, this is the chordal
measure $\PP_{a,b;D_R}$ of \eqref{eq:saw-measure}, restricted to walks whose first step is $a\to a-e_d$.
\begin{itemize}
\item In the fixed embedding this restriction is no constraint: the horizontal neighbours of $a$ are at
distance $(1+(z_{\rm top}+1)^2)^{1/2}>R$ from $c$, so $a-e_d$ is the only neighbour of $a$ in $D_R$, and the
ensemble is exactly the chordal SAW from $a$ to $b$ in $D_R$.
\item With a random centre, $a$ can have a second neighbour in $D_R$, one horizontal step away; walks
starting with that step are not sampled. This occurs in $0.19$--$0.06\%$ of the batches in $d=2$
($R=64.5$--$256.5$) and $0.60$--$0.22\%$ in $d=3$ ($R=32.5$--$96.5$). It modifies the measure only at the start
point and is expected to change amplitudes, not exponents or angular laws (not tested separately).
\end{itemize}

\emph{First version of the sampler.} In the fixed-embedding runs of Table~\ref{tab:centre}, a step from an
interior site back onto $a$ was allowed and recorded as an exit at $\theta=0$. Such walks fall only in the
first angular bin, which is excluded from all fits; since observables are normalised bin by bin, the values
of Table~\ref{tab:centre} are not affected. All other runs forbid this step.

\emph{Fugacities.} $z_c=1/\mu$ with $\mu_2=2.63815853032790(3)$ \cite{JacobsenScullardGuttmann},
$\mu_3=4.684039931(27)$ \cite{Clisby13} and $\mu_4=6.774043(5)$ \cite{OwczarekPrellberg}; the uncertainty on
$\mu_3$ changes the weight of walks of $5000$ steps by less than $3\times10^{-5}$. For the random-walk control
the self-avoidance constraint is removed and $z_c=1/(2d)$.

\subsection{Sampler}
\label{app:num-sampler}

Walks are grown step by step in a depth-first recursion (PERM \cite{Grassberger97}, in the variant with
distinct continuations of \cite{HsuNadlerGrassberger}). At each step the walk of current weight $W$ has
$k$ allowed moves (exits included); Rosenbluth sampling would choose one uniformly with new weight
$W k z_c$. Population control is applied relative to the importance function
\begin{equation}
W^*(x)=\max\big(1,|x-a|/\ell\big)^{-q},\qquad \ell=R/12,\quad q=2\ (\text{or }2.5),
\end{equation}
which compensates the decay of the weight of walks that penetrate deep into the ball. With
$\omega=Wkz_c/W^*$: if $\omega>2$, $m=\min(k,\lfloor\omega\rfloor)$ distinct continuations are made, each with
weight $Wkz_c/m$; if $\omega<1/2$, the walk survives with probability $2\omega$ and weight $W^*/2$, and it is
pruned otherwise; in between, one continuation is chosen with weight $Wkz_c$. In all cases the expected
weight carried to any given continuation is $Wz_c$, so that the estimator of the weighted measure is
unbiased for every choice of $W^*$. Each run consists of batches of independent tours; errors are jackknife
errors over $20$--$40$ blocks of batches, with refitting in each jackknife sample.

\subsection{Observables}
\label{app:num-observables}

\begin{itemize}
\item \emph{Centre.} Running counters of the number of visited sites with $|x-c|<r$, $r=1,\dots,4$, are updated
during the recursion and read at each exit, binned in the exit angle (50 bins uniform in $u=\sin^2(\theta/2)$ in
$d=3$, uniform in $\theta$ in $d=2,4$).
\item \emph{Probes on the axis.} Thirteen balls $B_j=\{x:|x-c-z_jR\,e|<r_p\}$, $z_j=j/8$, $j=-6,\dots,6$,
$e=(a-c)/|a-c|$, with $r_p=2,3,4,6$ at $R=32.5,48.5,64.5,96.5$ ($r_p/R\approx0.06$; the probes are disjoint).
\item \emph{Rings off the axis.} Probe balls centred at $c+r_x(\cos\theta_x\,e+\sin\theta_x(\cos\varphi_x\,e_1
+\sin\varphi_x\,e_2))$, with $e_1,e_2$ orthonormal to $e$ and $(r_x/R,\theta_x)=(0.25,90^\circ)$, $(0.5,45^\circ)$,
$(0.5,90^\circ)$, $(0.5,135^\circ)$, $(0.75,90^\circ)$, up to $16$ azimuths $\varphi_x$ per ring, rotated by a random angle per batch; densities are recorded per cell (10 exit-angle bins
$\times$ 6 bins of the azimuth of $b$ relative to the probe), and the probes of a ring are pooled by symmetry.
\item \emph{Boundary hits.} For each $\varepsilon\in\{2,3,4,6,8\}$, a Fibonacci lattice of $N_\varepsilon$ points on the
unit sphere \cite{Gonzalez10} with $N_\varepsilon$ maximal such that the $\varepsilon$-neighbourhoods are disjoint
($N_\varepsilon=494,\dots,36$ at $R=32.5$ and $4388,\dots,323$ at $R=96.5$), rotated by a uniform random rotation
(from a uniform unit quaternion \cite{Shoemake92}) in each batch. Every pair (exit $b$, grid point $x_b$) is
assigned to a cell of 10 bins in each of the angles $(a,b)$, $(a,x_b)$, $(b,x_b)$; each cell accumulates the total exit
weight and the exit weight of the walks that visited the $\varepsilon$-neighbourhood of $x_b$. Hits are tracked by
a counter per grid point and a stack of touched points, so that the cost is proportional to the number of
points actually approached.
\item \emph{Near-wall shell.} Every visit to a site at depth $R-|x-c|<R/4$ is recorded in a cell (exit bin,
angles to $a$ and $b$, depth bin with edges $0,1,2,3,4,5,6,8,10,12,15,18,22$).
\end{itemize}
The typical run uses $10^{10}$ to $3\times10^{10}$ walk steps; the total cost of the analysed runs is of order
fifteen core-hours.

\subsection{Analysis}
\label{app:num-analysis}

\emph{Centre.} The model $A\,\sin^p(\theta/2)$ is averaged over each bin with the measured exit density
$\propto\sin^{-2\hd}(\theta/2)$ per unit boundary measure,
\begin{equation}
\bar m_t(p)=\frac{\int_{{\rm bin}\,t}\sin^{p-2\hd}(\theta/2)\,\dd\sigma}{\int_{{\rm bin}\,t}\sin^{-2\hd}(\theta/2)\,\dd\sigma},
\qquad \rho_R(r,t)\simeq A\,\bar m_t(p),
\end{equation}
with the first two bins excluded ($\theta\lesssim23^\circ$ in $d=3$). The finite-$r$ drift is removed by the fit
$p(r)=p_0+\alpha(r/R)^2$, $r=1,\dots,4$; there is no linear term because averaging a smooth density over a ball
cancels the term linear in the position. The small-angle exponent uses the first $30\%$ of the bins.

\emph{Off-centre.} The model \eqref{eq:probe-model} is averaged over the probe ball (radius $r_p/(R+\delta)$,
$128$ points) and over the exit bin (with the exit weight). Replacing the ball average by the value at the
probe centre would lower $p$ by $0.02$ in $d=3$.

\emph{Boundary hits.} The model $K_\varepsilon\la Y^{p_Y}\ra_{\rm cell}$ is averaged over each cell ($x_b$ uniform on
the sphere, $b$ with the exit weight). Cells are grouped into 14 bins of the cell-averaged $Y$ with equal numbers
of cells; hit weights and total weights are summed within each bin before the ratio is taken, and the bin
ratios are fitted. Fits to individual cells are biased when hits are rare (small $\varepsilon$, large $R$, small
$Y$), because the error of a cell is estimated from its own events, so that a cell that fluctuated low receives
a small error and pulls the fit: per-cell fits gave $p_Y$ up to $3.15$ for the random walk at $R=96.5$ (exact
$3$) and $2.1$--$2.4$ for the 2D SAW at $R\geq128.5$ (exact $2$), against $3.00$--$3.02$ and $1.94$--$2.04$ with
pooling. With $p_Y=3$ fixed, the amplitudes $K_\varepsilon(R)$ give the size exponent $x_R$.

\emph{Near-wall profile.} The covariant form is averaged over the cells of the shell histogram, with lattice
positions divided by $R+\delta$, and fitted with $A,\Delta,p,\delta$ free. The wall shift $\delta$ and $\Delta$ are
strongly correlated over the depth window: a change of $0.1$ in $\delta$ moves $\dF=p-\Delta$ by $0.02$--$0.04$.
For the random walk, the free shift gives $\dF=2.01(2)$ (exact $2$) while the bulk shift of the probe fits gives a
value $2$--$2.5\%$ too high; we therefore use the free shift.

\emph{Errors.} The scatter of eight independent sub-samples, compared with the jackknife errors, gives ratios
between $0.56$ and $1.9$, with mean $\approx1.3$; all errors quoted are jackknife errors multiplied by $1.3$. This
factor is itself uncertain by about $25\%$. $\chi^2/\mathrm{dof}$ values ignore correlations between bins sharing
walks and are indicative only.

\subsection{Validation}
\label{app:num-checks}

\begin{itemize}
\item \emph{Unbiasedness.} Exact enumeration in small balls ($d=2$, $R=3.3$; $d=3$, $R=2.1$; $d=4$, $R=1.5$), with
and without enrichment and with the same rules at the start site as the sampler being tested: every histogram
cell and occupation number agrees within errors ($\chi^2/\mathrm{dof}=0.45$--$1.3$).
\item \emph{Random-walk mode.} Exact Green functions $(1-xM)^{-1}$, with $M$ the adjacency matrix of the lattice ball (dense inverse at $R=5.5$ and
$9.5$, sparse conjugate gradients or LU up to $R=64.5$ and $96.5$) reproduce the exit weights, centre and probe
densities, ring densities, hit probabilities and shell histograms of the sampler ($\chi^2/\mathrm{dof}=0.5$--$1.4$
with raw jackknife errors, over $23$ to $1181$ cells).
\item \emph{Exponents.} In $d=2$ the simulations give $p=1.995(3)$ (exact $2$), $\Db=0.666(5)$ (exact $2/3$) and
$2\hd=1.253(2)$ (exact $5/4$). In $d=3$ they give $2\hd=2.653$--$2.660$, to be compared with
$2\hd=1+\eta_\parallel=2.664$ from $\eta_\parallel=1-\gamma_{11}/\nu$ and $\gamma_{11}=-0.390(2)$ \cite{Grassberger05},
and with $2.659$ from $\gamma_1=0.6786(12)$ \cite{Grassberger05}, $\gamma=1.15695300(95)$ \cite{Clisby17} and the
Barber relation $2\gamma_1-\gamma_{11}=\gamma+\nu$ \cite{Barber73}.
\item \emph{Formulas.} All analytic formulas used in the fits (disc map, cross-ratios, inversion, Brownian
excursion density, on-axis cross-ratio $\chi(z,\theta)=(1+z)^2(1-\cos\theta)/(2(1+z^2-2z\cos\theta))$, boundary
blocks) were checked symbolically and numerically at random configurations in $d=1,\dots,5$.
\item \emph{Random rotations and grids.} Orthogonality and second moments of the random rotations, and the
minimal spacing $\geq2\varepsilon+0.5$ of every hit grid, were checked in the runs.
\end{itemize}

%%%% ---- biblio.tex ----

\end{document}